\documentclass[a4paper,fleqn]{cas-sc}

\usepackage[authoryear,longnamesfirst]{natbib}
\usepackage[normalem]{ulem} 

\usepackage{needspace}

\def\tsc#1{\csdef{#1}{\textsc{\lowercase{#1}}\xspace}}
\tsc{WGM}
\tsc{QE}

\begin{document}
\let\WriteBookmarks\relax
\def\floatpagepagefraction{1}
\def\textpagefraction{.001}


\shorttitle{Effects of Discretization on MHD Turbulence}

\shortauthors{Wendeln et al.}  

\title [mode = title]{The Eﬀect of Numerical Discretization on Dissipation Scales in Ideal Magnetohydrodynamic Turbulence Simulations}  


\author[1,2]{Carolyn Wendeln}[orcid=0000-0001-9900-1123]

\cormark[1]

\cortext[1]{Corresponding author}

\ead{wendelnc@msu.edu}

\credit{Writing – review $\&$ editing, Writing – original draft, Visualization, Software, Methodology, Investigation, Formal analysis, Conceptualization}

\affiliation[1]{organization={Computational Mathematics, Science and Engineering, Michigan State University},
            city={East Lansing},
            postcode={48824}, 
            state={MI},
            country={USA}}

\affiliation[2]{organization={Physics and Astronomy, Michigan State University},
            city={East Lansing},
            postcode={48824}, 
            state={MI},
            country={USA}}
            
\author[1,3]{Andrew Christlieb}[orcid=0000-0002-5395-5455]

\credit{Writing – review $\&$ editing, Supervision, Project administration, Methodology, Funding acquisition, Conceptualization}

\affiliation[3]{organization={Mathematics, Michigan State University},
            city={East Lansing},
            postcode={48824}, 
            state={MI},
            country={USA}}

\author[1,2]{Brian W. O’Shea}[orcid=0000-0002-2786-0348]

\credit{Writing – review $\&$ editing, Supervision, Project administration, Methodology, Funding acquisition, Conceptualization}

\author[4]{Philipp Grete}[orcid=0000-0003-3555-9886]

\credit{Writing – review $\&$ editing, Methodology, Conceptualization}

\affiliation[4]{organization={Hamburg Observatory, University of Hamburg},
            city={Gojenbergsweg 112},
            postcode={21029}, 
            state={Hamburg},
            country={Germany}}

\begin{abstract}
Magnetized turbulence is ubiquitous throughout astrophysical and terrestrial plasmas, and yet our understanding of its most basic form, ideal magnetohydrodynamic (MHD) turbulence, remains far from complete. A central challenge lies in characterizing energy transport both within and between kinetic and magnetic reservoirs and across a wide range of physical scales. Large-scale numerical simulations provide an important means of investigating these processes, but the numerical dissipation associated with lower-order methods can limit their ability to resolve the turbulent energy cascade. In this work, we introduce \textsc{Spartha}, an arbitrarily high-order weighted essentially non-oscillatory code for modeling ideal MHD turbulence. We verify the code using standard one-, two-, and three-dimensional hydrodynamic and MHD test problems, demonstrating its accuracy, robustness, and ability to capture complex flow structures. We then study forced, nearly isothermal MHD turbulence in subsonic and nearly incompressible regimes, comparing the high-order \textsc{Spartha} code with \textsc{AthenaPK}, a second-order finite-volume code. Using energy spectra, shell-to-shell transfer functions, and scale-wise energy budgets, we examine how numerical formulation and reconstruction order shape the turbulent energy cascade. We find that higher-order reconstruction extends the energy spectra to smaller spatial scales, shifting the onset of numerical dissipation toward higher wavenumbers and producing a sharper dissipation profile. These results highlight how numerical formulation governs the onset and structure of numerical dissipation, with direct implications for resolving the turbulent energy cascade.
\end{abstract}


\maketitle

\section{Introduction} \label{section:Introduction}

Turbulence remains one of the most fundamental and long-standing problems in plasma physics. Understanding and quantifying the statistical properties of magnetohydrodynamic (MHD) turbulence is essential for explaining a wide range of processes in terrestrial and astrophysical plasmas. These include laboratory experiments involving tokamaks and Z-pinches \cite{tzeferacos_laboratory_2018, haines_review_2011}, energy transport in the solar convection zone \cite{miesch_large-scale_2005}, and angular momentum transport in accretion disks \cite{balbus_instability_1998}. Laboratory measurements and astrophysical observations often provide incomplete spatial and temporal information, making MHD turbulence simulations an important tool for interpreting observations and investigating the underlying physical processes. However, simulating turbulent dynamics presents significant challenges due to the nonlinear interactions that couple a broad range of spatial and temporal scales.

In the widely-used Kolmogorov model of hydrodynamic turbulence, energy is injected at large scales and transferred through nonlinear interactions toward smaller scales, where it is ultimately dissipated by viscosity. The energy injection scale is defined by a characteristic length $L$, corresponding to a wavenumber $k \sim 2\pi/L$. The separation between the injection and dissipation scales is quantified by the Reynolds number, $Re = UL/\nu$, where $U$ is a characteristic velocity scale and $\nu$ is the kinematic viscosity. Between the energy injection and dissipation scales, an inertial range develops in which energy is transferred across scales with relatively little direct influence from forcing and viscous dissipation. For classical homogeneous, isotropic turbulence, the energy spectrum within this range is expected to follow the Kolmogorov scaling $E(k) \propto k^{-5/3}$ \cite{kolmogorov_dissipation_1941}. Accurately capturing the energy cascade numerically requires resolving a broad range of dynamically relevant scales, which poses significant challenges for simulations at practical spatial resolutions. 

MHD turbulence introduces additional complexity through the magnetic field, which provides additional pathways for energy transfer and exchange. In addition to the kinetic energy cascade, magnetic energy can be transported across spatial scales and exchange energy with the velocity field through magnetic tension and magnetic pressure \cite{alexakis_shell--shell_2005, grete_energy_2017}. Depending on the physical conditions and the quantities being considered, MHD turbulence can also exhibit non-local inverse transfer, in which magnetic energy accumulates at larger spatial scales driven by the transfer of energy from smaller scales. These coupled dynamics have motivated competing theoretical predictions for the inertial-range kinetic energy spectrum, including scalings proportional to $k^{-3/2}$ and $k^{-5/3}$ \cite{iroshnikov_turbulence_1964, kraichnan_inertial-range_1965, sridhar_toward_1994, goldreich_toward_1995, boldyrev_spectrum_2006} even though in practice $k^{-4/3}$ is often found in the sub-sonic, super-Alfv\'enic regime \cite{grete_as_2021}. The resulting turbulent dynamics depend not only on the nonlinear transfer within each field but also on the exchange of energy between kinetic and magnetic reservoirs. Furthermore, magnetic dissipation introduces a resistive scale characterized by the resistive wavenumber $k_\eta$, while viscous dissipation acts near the viscous wavenumber $k_\nu$. The relative importance of these scales is governed in part by the magnetic Reynolds number, $Rm = UL/\eta$, and the magnetic Prandtl number, $Pm = Rm/Re = \nu/\eta$, where $\eta$ is the magnetic diffusivity. Capturing the interactions between these scales and the associated energy-transfer mechanisms is therefore fundamental to numerical studies of MHD turbulence.

Direct numerical simulations (DNS) attempt to resolve the full range of dynamically relevant scales, from the energy-containing range to the smallest dissipative scales. For high-Reynolds-number turbulence, however, the computational cost of resolving this entire range can become infeasible. Large-eddy simulations (LES) offer an alternative by explicitly resolving the larger scales while modeling the effects of unresolved subgrid scales (SGS) \cite{schmidt_large_2015, schmidt-bruckner_large_2025}. Although SGS modeling is well established for hydrodynamic turbulence, its application to MHD turbulence presents additional challenges. The magnetic field couples spatially separated regions of the flow and enables energy transfer that is not necessarily restricted to neighboring scales or directed exclusively toward smaller scales \cite[see, e.g.,][]{grete_energy_2017, beresnyak_mhd_2019, schekochihin_mhd_2022, grete_as_2023}. Consequently, the influence of unresolved scales on the resolved dynamics can be particularly difficult to characterize using conventional SGS closures used for hydrodynamic turbulence. Developing accurate numerical methods and improving our understanding of the interactions between resolved and unresolved scales are therefore important steps toward more reliable simulations and, ultimately, more effective SGS models for turbulent, magnetized plasmas.

An alternative to explicitly modeling SGS contributions is implicit large-eddy simulation (ILES), which relies on the numerical dissipation inherent to the discretization to represent the effects of unresolved scales. Although ILES eliminates the need for an explicit SGS closure, its accuracy is critically dependent on the ability of the numerical method to represent energy transfer across scales. Discretization errors can introduce artificial dissipation, which becomes particularly influential near the grid scale, where small-scale structures are least well resolved. For many commonly used schemes, leading-order truncation errors can produce effects resembling viscous or resistive diffusion \cite{margolin_design_2005,grinstein_implicit_2007,grete_as_2021}, thereby influencing the effective dissipation scale and the range of the turbulent cascade captured by the simulation. This numerical dissipation does not correspond to the actual physical viscosity and resistivity of the plasma, and its scale dependence can vary with the numerical formulation and reconstruction order. Consequently, the apparent truncation of the energy cascade in a simulation can reflect the properties of the numerical method as well as the underlying physical dynamics.

One approach to reducing these numerical effects is to increase the order of accuracy of the spatial discretization. Higher-order methods can reduce truncation errors in smooth regions and potentially extend the range of dynamically relevant scales that can be resolved at a given grid resolution. However, formal order of accuracy alone does not fully characterize a method's behavior in turbulent flows, where nonlinear interactions, steep gradients, and coupling between the velocity and magnetic fields can influence numerical dissipation and energy transfer. In particular, evaluating a numerical method solely through its energy spectra may not fully capture how energy is redistributed between kinetic and magnetic fields or how individual transfer mechanisms vary across scales. A more complete assessment therefore requires complementary diagnostics that characterize both the spectral distribution of energy and the underlying scale-to-scale transfer processes.

In this work, we extend the Unstaggered Constrained Transport (UCT) framework for ideal MHD \cite{rossmanith_unstaggered_2006, helzel_unstaggered_2011, helzel_high-order_2013, christlieb_finite_2014} to arbitrarily high order and implement the resulting method in a new code, \textsc{Spartha} \cite{spartha}. We first describe the computational framework in Section \ref{section:ComputationalFramework} and validate \textsc{Spartha} against a range of standard numerical tests in Section \ref{section:Numerical Tests}. In Section \ref{section:MHDTurbulence}, we investigate forced, nearly isothermal MHD turbulence in subsonic and nearly incompressible regimes, comparing different reconstruction orders in \textsc{Spartha} with a different, shock-capturing, finite-volume MHD code \textsc{AthenaPK} \cite{parthenon-hpc-labathenapk}. Section \ref{section:Discussion} discusses the implications of these results, and Section \ref{section:Conclusions} summarizes our main findings and conclusions. Through this analysis, we aim to establish a more comprehensive understanding of how high-order numerical methods influence the representation of turbulent MHD dynamics and to provide a foundation for future studies of numerical dissipation and SGS modeling.

\section{Computational Framework} \label{section:ComputationalFramework}

In this work, we introduce \textsc{Spartha} \cite{spartha}, an arbitrarily high-order code for ideal MHD. It sits on the block-structured and performance-portable frameworks of \textsc{Parthenon} \cite{grete_parthenon_2023} and \textsc{Kokkos} \cite{carter_edwards_kokkos_2014}. \textsc{Spartha} combines finite-difference Weighted Essentially Non-Oscillatory (\textsc{WENO}) schemes with Unstaggered Constrained Transport \cite{rossmanith_unstaggered_2006, helzel_unstaggered_2011, helzel_high-order_2013, christlieb_finite_2014}. Within this UCT framework, the magnetic vector potential is evolved alongside the MHD system, allowing the magnetic field to be reconstructed through its discrete curl while preserving the divergence-free constraint. In the following subsections, we introduce the governing equations, derive the evolution equation for the magnetic vector potential, and present the UCT time-stepping procedure. We then describe the spatial discretization of the MHD system and the magnetic vector potential, followed by the discrete curl used to reconstruct the magnetic field.

\subsection{The Ideal MHD Equations} \label{subsection:IdealMHD}

The compressible ideal MHD equations in conservative form are given by

\begin{equation}
\partial_{t}
\begin{bmatrix}
\rho \\
\rho \mathbf{u} \\
\mathcal{E} \\
\mathbf{B} \\
\end{bmatrix}
+ \nabla \cdot
\begin{bmatrix}
\rho \mathbf{u}  \\
\rho \mathbf{u} \otimes \mathbf{u} + ( p + \frac{1}{2} \lVert \mathbf{B} \rVert ^2 ) \mathbb{I} - \mathbf{B} \otimes \mathbf{B}
 \\
\mathbf{u} ( \mathcal{E} + p + \frac{1}{2} \lVert \mathbf{B} \rVert ^2) -  \mathbf{B} (\mathbf{u} \cdot \mathbf{B}) \\
\mathbf{u} \otimes \mathbf{B} - \mathbf{B} \otimes \mathbf{u} \\
\end{bmatrix}
= \mathbf{0}, 
\label{eqn:MHD_System}
\end{equation}

\begin{equation}
    \nabla \cdot \mathbf{B} = 0,
\label{eqn:MHD_Involution}
\end{equation}

\noindent where $\rho$, $\rho \mathbf{u} = (\rho u^x, \rho u^y, \rho u^z)$, and $\mathcal{E}$ are the total mass, momentum, and total energy densities, respectively, and $\mathbf{B} = (B^x, B^y, B^z)$ is the magnetic field in units where $\mu_0 = 1$. The symbol $\lVert \cdot \rVert ^2$ denotes the Euclidean vector norm, and $\mathbb{I}$ is a $3 \times 3$ identity matrix. The thermal pressure, $p$, is determined from the conserved variables through the ideal-gas equation of state

\begin{equation}
p = (\gamma - 1) \left( \mathcal{E} - \frac{1}{2} \rho \lVert \mathbf{u} \rVert ^2 - \frac{1}{2} \lVert \mathbf{B} \rVert ^2 \right), \\ 
\label{eqn:MHD_Pressure}
\end{equation}

\noindent where $\gamma$ is the adiabatic index. The ideal MHD equations form a system of hyperbolic conservation laws subject to the divergence-free involution, Eq. \eqref{eqn:MHD_Involution}. For any exact solution of the MHD system, this condition is preserved in time, provided that the initial magnetic field is divergence free. Equivalently, if $\nabla \cdot \mathbf{B} = 0$ at $t = 0$, it remains satisfied for all $t > 0$. Discretization errors can violate this constraint in numerical simulations, however, which can lead to numerical instabilities and unphysical solutions \cite{brackbill_effect_1980, evans_simulation_1988, powell_approximate_1997, toth_b0_2000, dedner_hyperbolic_2002, rossmanith_unstaggered_2006}

To satisfy this divergence-free involution, \textsc{Spartha} employs the UCT method of Rossmanith \cite{rossmanith_unstaggered_2006}, which evolves the magnetic vector potential $\mathbf{A} = (A^x, A^y, A^z)$ and recovers the magnetic field through $\mathbf{B}=\nabla\times\mathbf{A}$. Since the divergence of a curl is identically zero, this formulation ensures that the magnetic field remains divergence-free by construction, up to numerical precision. Originally introduced in two dimensions, the UCT method was generalized to three dimensions by Helzel et al. \cite{helzel_unstaggered_2011, helzel_high-order_2013} and subsequently incorporated into a fifth-order finite-difference \textsc{WENO} formulation by Christlieb et al. \cite{christlieb_finite_2014}. In this work, we extend the latter approach to arbitrarily high order.  The following subsection derives the evolution equation for the magnetic vector potential, which forms the basis of the UCT formulation employed in \textsc{Spartha}.

\Needspace{5\baselineskip}

\subsection{Evolution of the Magnetic Vector Potential} \label{subsection:MagneticPotential}

Because it is divergence free, the magnetic field $\mathbf{B}$ can be written as the curl of a magnetic vector potential $\mathbf{A}$

\begin{equation}
    \mathbf{B} = \nabla \times\mathbf{A}.
\label{eqn:B_equal_nabla_times_A}
\end{equation}

\noindent To derive an evolution equation for $\mathbf{A}$, we start by writing the induction equation in Eq. \eqref{eqn:MHD_System} in curl form

\begin{equation}
   \partial_{t} \mathbf{B} + \nabla \times (\mathbf{B} \times \mathbf{u}) = 0,
\label{eqn:Induction_eqn_curl_form}
\end{equation}

\noindent where we have used the vector identity $\nabla \cdot (\mathbf{u} \otimes \mathbf{B} - \mathbf{B} \otimes \mathbf{u}) = \nabla \times (\mathbf{B} \times \mathbf{u})$. Substituting Eq. \eqref{eqn:B_equal_nabla_times_A} into Eq. \eqref{eqn:Induction_eqn_curl_form} yields

\begin{equation}
    \nabla \times \left( \partial_{t} \mathbf{A} + (\nabla \times \mathbf{A}) \times \mathbf{u}  \right) = 0.
\label{eqn:CurlA_in_Induction}
\end{equation}

\noindent The relation Eq. \eqref{eqn:CurlA_in_Induction} implies the existence of an arbitrary scalar function $\psi$ such that

\begin{equation}
\partial_{t} \mathbf{A} + (\nabla \times \mathbf{A}) \times \mathbf{u} = - \nabla \psi.
\end{equation}

\noindent Different choices of $\psi$ correspond to different gauge conditions. After investigating several gauge conditions, Helzel et al. \cite{helzel_unstaggered_2011} found that the Weyl gauge, $\psi = 0$, provided stable solutions. This gauge has also been adopted in other constrained transport methods (e.g., \cite{londrillo_high-order_2000, toth_b0_2000}). With this choice, the evolution equation for the magnetic vector potential becomes

\begin{equation}
\partial_{t} \mathbf{A} + (\nabla \times \mathbf{A}) \times \mathbf{u} = 0,
\label{eqn:Vector_Potential_Evolution}
\end{equation}

\noindent which can be expressed as a nonconservative quasilinear system in three dimensions

\begin{equation}
\partial_{t} \mathbf{A} + N_1 \partial_{x} \mathbf{A} +  N_2 \partial_{y} \mathbf{A} +  N_3 \partial_{z} \mathbf{A}  = 0,
\label{eqn:3D_Vector_Potential}
\end{equation}

\noindent where the coefficient matrices are given by

\begin{equation}
N_1 =
\begin{bmatrix}
0 & -u^y & -u^z \\
0 & u^x & 0 \\
0 & 0 & u^x
\end{bmatrix},
\quad
N_2 =
\begin{bmatrix}
u^y & 0 & 0 \\
- u^x & 0 & -u^z \\
0 & 0 & u^y
\end{bmatrix},
\quad
N_3 =
\begin{bmatrix}
u^z & 0 & 0 \\
0 & u^z & 0 \\
- u^x & -u^y & 0
\end{bmatrix}.  
\label{eqn:3D_Vector_Potential_Coefficients}
\end{equation}

\noindent One difficulty with the system Eqs.~\eqref{eqn:3D_Vector_Potential}--\eqref{eqn:3D_Vector_Potential_Coefficients} is that it is only weakly hyperbolic \cite{helzel_unstaggered_2011}. This occurs because, for certain propagation directions, the flux Jacobian does not possess a complete set of linearly independent right eigenvectors, which can lead to numerical difficulties. To address this issue, Helzel et al. introduced explicit artificial resistivity terms into the magnetic vector potential equation. We adopt the same approach, with the details of the resistivity formulation provided in Section \ref{subsection:MathcalH}.

The behavior of the divergence-free constraint also depends on the dimensionality of the system. In one dimension, the divergence-free constraint Eq. \eqref{eqn:MHD_Involution} reduces to $\partial_x B^x=0$, ensuring that $B^x$ is spatially constant without requiring a UCT correction. In multiple dimensions, however, maintaining this constraint presents a greater numerical challenge. In two dimensions, where $\partial_z=0$, the divergence-free constraint becomes

\begin{equation}
\nabla\cdot\mathbf{B} = \partial_x B^x+\partial_y B^y=0.
\end{equation}

\noindent Since this constraint does not involve $B^z$, the in-plane magnetic field can be represented entirely in terms of the out-of-plane component of the magnetic vector potential, $A^z$, by setting $\mathbf{A}=(0, 0, A^z)$. The magnetic field components are then given by

\begin{equation}
    B^x = \partial_y A^z \qquad \text{and} \qquad 
    B^y = -\partial_x A^z.
\end{equation}

\noindent Under this two-dimensional formulation, Eq. \eqref{eqn:3D_Vector_Potential} reduces to a scalar advection equation

\begin{equation}
    \partial_t A^z + u^x \partial_x A^z + u^y \partial_y A^z = 0, 
\label{eqn:2D_Mag_Pot_Evolution}
\end{equation}

\noindent which is strongly hyperbolic. This scalar formulation provides the basis for the Hamilton--Jacobi discretization described in Section \ref{subsection:MathcalH}. In the following subsection, we detail the UCT time-stepping procedure used to evolve the magnetic vector potential alongside the conserved MHD variables.

\subsection{Time Discretization of the Unstaggered Constrained Transport Algorithm} \label{subsection:UCT}

The UCT framework maintains the divergence-free involution for all time by evolving the magnetic vector potential $Q_{\text{A}} = (\mathbf{A}$) alongside the conserved variables $Q_{\text{MHD}} =(\rho, \rho\mathbf{u}, \mathcal{E},\mathbf{B})$. A single time step of the UCT method, advancing the solution from $t=t^n$ to $t=t^{n+1}$, consists of the following steps:

\begin{itemize}

\item[] \textbf{Step 0}: Start with the current states $Q_{\text{MHD}}^n$ and $Q_{\text{A}}^n$ at time $t = t^n$.

\item[] \textbf{Step 1}: Advance the MHD system and magnetic vector potential independently:

\begin{align}
Q_{\text{MHD}}^* 
    &= Q_{\text{MHD}}^n 
    + \Delta t \mathcal{L}(Q_{\text{MHD}}^n), \\[10pt]
Q_{\text{A}}^{n+1} 
    &= Q_{\text{A}}^n 
    + \Delta t \mathcal{H}(Q_{\text{A}}^n, \mathbf{u}^n),
\end{align}

where $Q_{\text{MHD}}^* = (\rho^{n+1}, \rho \mathbf{u}^{n+1}, \mathcal{E}^*,\mathbf{B}^*)$ and $Q_{\text{A}}^{n+1} = (\mathbf{A}^{n+1})$. $\mathbf{B}^*$ is the predicted magnetic field that does not satisfy the divergence free constraint and $\mathcal{E}^*$ is the predicted energy. The spatial discretization operators $\mathcal{L}$ and $\mathcal{H}$ are described in Sections \ref{subsection:MathcalL} and \ref{subsection:MathcalH}, respectively.

\item[] \textbf{Step 2}: Replace the predicted magnetic field $\mathbf{B}^*$ with a discrete curl of the updated magnetic vector potential:

\begin{align}
    \mathbf{B}^{n+1} = \nabla \times Q_A^{n+1}.
\end{align}

The discrete curl used to recover the magnetic field is described in Section \ref{subsection:DiscreteCurl}.

\item[] \textbf{Step 3}: Set the total energy density $\mathcal{E}^{n+1}$ based on one of the following options:

\begin{enumerate}
\item[] \textbf{Option 1}: Conserve total energy: 
\begin{align}
    \mathcal{E}^{n+1} = \mathcal{E}^{*}.
\end{align}
\item[] \textbf{Option 2}: Keep the pressure the same before and after the magnetic field correction step:
\begin{align}
    \mathcal{E}^{n+1} = \mathcal{E}^{*} + \frac{1}{2} (\lVert \mathbf{B}^{n+1} \rVert ^2 - \lVert \mathbf{B}^{*} \rVert ^2).
\end{align}

\end{enumerate}

\end{itemize}

Option 2 can help preserve pressure positivity in low-pressure regimes, improving numerical stability at the cost of exact energy conservation. In this work, we use Option 1 to retain the total energy obtained from the conservative MHD update. For clarity, the UCT procedure is presented here using forward Euler time stepping. Higher-order strong-stability-preserving Runge--Kutta (SSP-RK) methods can be formulated as convex combinations of forward Euler steps, allowing the UCT procedure to be applied at each stage. We employ explicit Runge--Kutta methods for time integration, with the third-order SSP-RK method (SSP-RK3) used for most simulations. This method retains the strong stability properties of forward Euler time stepping while providing third-order temporal accuracy \cite{gottlieb_strong_2001}. Throughout this work, we use the same temporal integrator across all spatial reconstruction orders, as we expect spatial discretization errors to dominate over temporal errors. With the temporal integration procedure established, we next describe the spatial discretization of the MHD equations.

\Needspace{5\baselineskip}

\subsection{Spatial Discretization of the Ideal MHD Equations} \label{subsection:MathcalL}

We write the semi-discrete form of the MHD equations in Eq. \eqref{eqn:MHD_System} as follows:

\begin{equation}
Q_{\text{MHD}}^{'} (t) = \mathcal{L}(Q_{\text{MHD}}(t)),
\end{equation}

\noindent where $Q_{\text{MHD}} = (\rho, \rho \mathbf{u}, \mathcal{E},\mathbf{B})$ and $\mathcal{L}$ represents the spatial discretization using a finite difference WENO method developed by Jiang and Wu \cite{jiang_high-order_1999}. We begin by outlining the basic WENO scheme for the one-dimensional ideal MHD equations, then briefly discuss its extension to higher dimensions. In one dimension, the MHD system can be written in conservative form as:

\begin{equation}
\frac{\partial \mathbf{q}}{\partial t} + \frac{\partial \mathbf{f}(\mathbf{q})}{\partial x} = 0,
\end{equation}

\noindent where 

\begin{equation}
\mathbf{q} = (\rho, \rho u^x, \rho u^y, \rho u^z, \mathcal{E}, B^x, B^y, B^z)^T,
\end{equation}

\begin{equation}
\mathbf{f}(\mathbf{q}) =
\begin{bmatrix}
\rho u^x \\
\rho u^xu^x + p + \frac{1}{2}(B^xB^x + B^yB^y + B^zB^z) - B^xB^x \\
\rho u^x u^y - B^x B^y \\
\rho u^x u^z - B^x B^z \\
u^x \left(\mathcal{E} + p + \frac{1}{2}(B^xB^x + B^yB^y + B^zB^z)\right) - B^x(u^x B^x + u^y B^y + u^z B^z) \\
0 \\
u^x B^y - u^y B^x \\
u^x B^z - u^z B^x
\end{bmatrix}.
\end{equation}

\noindent The scheme uses a conservative approximation to the spatial derivatives:

\begin{equation}
    \frac{d \mathbf{q}_i(t)}{dt} = - \frac{1}{\Delta x} 
    \left( \hat{\mathbf{f}}_{i+\frac{1}{2}} - \hat{\mathbf{f}}_{i-\frac{1}{2}} \right),
\end{equation}

\noindent where $\mathbf{q}_i(t)$ is the numerical approximation to the point value $\mathbf{q}(x_i , t)$ at grid point $x_i$ on a uniform grid. The numerical flux $\hat{\mathbf{f}}_{i+\frac{1}{2}}$ is obtained through a characteristic-wise \textsc{WENO} reconstruction at the half-grid point $x_{i+\frac{1}{2}}$. For clarity, we present the formulation for the fifth-order WENO scheme. The same procedure applies to the third-, seventh-, and ninth-order variants, with the stencil size adjusted according to the desired reconstruction order. We begin by evaluating the physical flux at each grid point $l$ in the stencil:

\begin{equation}
\mathbf{f}_l = \mathbf{f}(\mathbf{q}_l),
\end{equation}

\noindent where, for the fifth-order scheme, the stencil associated with the reconstruction at $x_{i+\frac{1}{2}}$ consists of the six grid points indexed by
$l = i-2,\ldots,i+3$. Next, the primitive variables, $\mathbf{w} = (\rho, u^x, u^y, u^z, p, B^x, B^y, B^z)^T$, are linearly averaged between the adjacent grid points $x_i$ and $x_{i+1}$ to estimate the primitive state at the half-grid point $x_{i+\frac{1}{2}}$:

\begin{equation}
\mathbf{w}_{i+\frac{1}{2}} = \frac{1}{2}(\mathbf{w}_i + \mathbf{w}_{i+1}).
\end{equation}

\noindent Since the ideal MHD system is hyperbolic, the flux Jacobian $\partial \mathbf{f}/\partial \mathbf{q}$ admits a spectral decomposition of the form:

\begin{equation}
    \frac{\partial \mathbf{f}}{\partial \mathbf{q}} = \mathbf{R}\boldsymbol{\Lambda}\mathbf{L},
\end{equation}

\noindent where $\boldsymbol{\Lambda}$ is a diagonal matrix of real eigenvalues, and $\mathbf{R}$ and $\mathbf{L} = \mathbf{R}^{-1}$ are the matrices of the right and left eigenvectors, respectively. In this work, we adopt the eigenvector scaling based on entropy variables proposed by Barth \cite{barth_numerical_1999}. These matrices are evaluated at each half-grid point using the averaged primitive state:

\begin{equation}
    \mathbf{R}_{i+\frac{1}{2}} = \mathbf{R}(\mathbf{w}_{i+\frac{1}{2}}),
     \qquad \text{and} \qquad
    \mathbf{L}_{i+\frac{1}{2}} = \mathbf{L}(\mathbf{w}_{i+\frac{1}{2}}).
\end{equation}

\noindent The eigenvector matrices are then used to project the conserved variables and physical fluxes onto the local characteristic fields:

\begin{equation}
\mathbf{V}_l = \mathbf{L}_{i+\frac{1}{2}}\mathbf{q}_l,
\qquad \text{and} \qquad
\mathbf{G}_l = \mathbf{L}_{i+\frac{1}{2}}\mathbf{f}_l.
\end{equation}

\noindent We then apply Lax--Friedrichs flux vector splitting to each characteristic component. At each grid point $l$, we denote the $m^{\text{th}}$ components of the projected solution $\mathbf{V}_l$ and flux $\mathbf{G}_l$ by $v_l$ and $g_l$, respectively, where $m=1,\ldots,8$ indexes the eight characteristic fields of the ideal MHD system. The positive and negative split fluxes are defined as:

\begin{equation}
g_l^{\pm} = \frac{1}{2}\left(g_l \pm \alpha^{m}v_l\right),
\end{equation}

\noindent where

\begin{equation}
\alpha^{m} = \max_l \left|\lambda^{m}(\mathbf{q}_l)\right|.
\end{equation}

\noindent In this expression, $\alpha^{m}$ denotes the maximum absolute eigenvalue associated with the $m^{\text{th}}$ characteristic field, taken over all grid points in the stencil. The positive and negative split fluxes are then reconstructed separately using \textsc{WENO}. The \textsc{WENO} method constructs multiple lower-order candidate approximations from overlapping substencils and combines them using nonlinear weights to obtain a higher-order approximation at $x_{i+\frac{1}{2}}$. In sufficiently smooth regions, these weights approach their optimal linear values, recovering the formal order of accuracy, while near discontinuities, smoothness indicators reduce the contributions from substencils containing nonsmooth features, limiting spurious oscillations. In this work, we use the classical Jiang--Shu \textsc{WENO} scheme (\textsc{WENO}-JS) for the third- and fifth-order reconstructions \cite{jiang_efficient_1996,shu_essentially_1998}, and the extension by Balsara and Shu for the seventh- and ninth-order \textsc{WENO} reconstructions \cite{balsara_monotonicity_2000}. Although alternative \textsc{WENO} formulations have been developed to improve reconstruction properties (see, e.g., \cite{acker_improved_2016, fu_review_2023}), we adopt these established formulations to isolate the effects of reconstruction order and avoid introducing additional variations in the reconstruction methodology. For the fifth-order scheme, the reconstruction operator $\Phi_{\mathrm{WENO5}}$ is applied to the positive and negative split fluxes using their respective stencils: 

\begin{equation}
\begin{aligned}
    \hat{g}^+_{i+1/2} = \Phi_{\mathrm{WENO5}} (g^+_{i-2},g^+_{i-1},g^+_{i},g^+_{i+1},g^+_{i+2}),\\[5pt]
    \hat{g}^-_{i+1/2} = \Phi_{\mathrm{WENO5}} (g^-_{i+3},g^-_{i+2},g^-_{i+1},g^-_{i},g^-_{i-1}).
\end{aligned}
\label{eq:Base_WENO}
\end{equation}

\noindent The split fluxes are summed  to obtain the $m^{\text{th}}$ component of the numerical flux in characteristic space:

 \begin{equation}
     \hat{g}_{i+\frac{1}{2}} = \hat{g}^+_{i+\frac{1}{2}} + \hat{g}^-_{i+\frac{1}{2}}.
 \end{equation}

\noindent Repeating this procedure for all eight components yields the numerical flux vector $\hat{\mathbf{G}}_{i+\frac{1}{2}}$. Finally, the flux is transformed back to conserved-variable space using the right eigenvector matrix evaluated at the interface:

 \begin{equation}
     \hat{\mathbf{f}}_{i+\frac{1}{2}} = \mathbf{R}_{i+\frac{1}{2}} \hat{\mathbf{G}}_{i+\frac{1}{2}}.
 \end{equation}
 
\noindent The extension to two and three dimensions follows naturally by applying the finite-difference \textsc{WENO} discretization to each coordinate direction separately. This dimension-by-dimension approach provides the multidimensional base scheme for the ideal MHD equations. The base scheme alone, however, does not guarantee a divergence-free magnetic field, and errors in $\nabla\cdot\mathbf{B}$ can lead to numerical instabilities. To enforce this constraint, we evolve the magnetic vector potential and use it to correct the magnetic field predicted by the base scheme. The following subsections describe the discretization of the vector-potential equation and its role in maintaining the divergence-free constraint.

\subsection{Spatial Discretization of the Magnetic Vector Potential} \label{subsection:MathcalH}

We write the semi-discrete form of the magnetic vector potential equation, Eq. \eqref{eqn:Vector_Potential_Evolution}, as the following:

\begin{equation}
    Q_{\text{A}}^{'}(t) = \mathcal{H}(Q_{\text{A}}(t), \mathbf{u}(t)),
\end{equation}

\noindent where $Q_{\text{A}}= (\mathbf{A}$) and $\mathcal{H}$ denotes the spatial discretization operator for the magnetic vector potential equation, including its dependence on the velocity field $\mathbf{u}$. We use the finite-difference \textsc{WENO} method of Jiang and Peng \cite{jiang_weighted_2000}, developed for Hamilton--Jacobi equations, to approximate the spatial derivatives of $\mathbf{A}$. In two dimensions, Eq. \eqref{eqn:2D_Mag_Pot_Evolution} can be written in Hamilton--Jacobi form as:

\begin{equation}
\partial_t A^z
+ H\left(x,y,t,\partial_x A^z,\partial_y A^z\right)=0,
\end{equation}

\noindent where the Hamiltonian is given by

\begin{equation}
H\left(x,y,t,\partial_x A^z,\partial_y A^z\right)
= u^x\partial_x A^z + u^y\partial_y A^z.
\end{equation}

\noindent Following Jiang and Peng \cite{jiang_weighted_2000}, we approximate the Hamiltonian using a local Lax--Friedrichs numerical Hamiltonian, $\hat{H}$, which yields the following semi-discrete evolution equation:

\begin{equation}
\begin{aligned}
    \frac{d A_{i,j}^{z} (t)}{dt}
    ={}& -\hat{H}\left(
    x_i,y_j,t,
    \partial_x A_{i,j}^{z-},
    \partial_x A_{i,j}^{z+},
    \partial_y A_{i,j}^{z-},
    \partial_y A_{i,j}^{z+}
    \right) \\[10pt]
    ={}& - \frac{u^x_{i,j}}{2}
    \left( \partial_x A_{i,j}^{z+}
    + \partial_x A_{i,j}^{z-} \right)
    - \frac{u^y_{i,j}}{2}
    \left( \partial_y A_{i,j}^{z+}
    + \partial_y A_{i,j}^{z-} \right) \\[5pt]
    &+ \frac{\alpha^1}{2}
    \left(\partial_x A_{i,j}^{z+}
    - \partial_x A_{i,j}^{z-}\right)
    + \frac{\alpha^2}{2}
    \left(\partial_y A_{i,j}^{z+}
    - \partial_y A_{i,j}^{z-}\right),
\end{aligned}
\end{equation}

\noindent where

\begin{equation}
    \alpha^1 = \max_{i,j} \left| u^x_{i,j} \right| \qquad \text{and} \qquad  \alpha^2 = \max_{i,j} \left| u^y_{i,j} \right|.
\end{equation}

\noindent The Lax--Friedrichs coefficients $\alpha^1$ and $\alpha^2$ are defined as the maximum absolute velocities over the local stencils in the $x$- and $y$-directions, respectively. For example, in the fifth-order scheme, the velocity stencils span $i-3$ to $i+3$ in the $x$-direction and $j-3$ to $j+3$ in the $y$-direction. The one-sided derivatives $\partial_x A_{i,j}^{z\pm}$ and $\partial_y A_{i,j}^{z\pm}$ are then computed using the following reconstructions:

\begin{equation}
\begin{aligned}
    \partial_x A_{i,j}^{z+} = \Phi_{\mathrm{WENO5}} \left( \frac{\Delta_x^+ A_{i+2,j}^z}{\Delta x},\frac{\Delta_x^+ A_{i+1,j}^z}{\Delta x},\frac{\Delta_x^+ A_{i,j}^z}{\Delta x},\frac{\Delta_x^+ A_{i-1,j}^z}{\Delta x},\frac{\Delta_x^+ A_{i-2,j}^z}{\Delta x} \right),  \\[5pt]
    \partial_x A_{i,j}^{z-} = \Phi_{\mathrm{WENO5}} \left( \frac{\Delta_x^+ A_{i-3,j}^z}{\Delta x},\frac{\Delta_x^+ A_{i-2,j}^z}{\Delta x},\frac{\Delta_x^+ A_{i-1,j}^z}{\Delta x},\frac{\Delta_x^+ A_{i,j}^z}{\Delta x},\frac{\Delta_x^+ A_{i+1,j}^z}{\Delta x} \right),  \\[5pt]
    \partial_y A_{i,j}^{z+} = \Phi_{\mathrm{WENO5}} \left( \frac{\Delta_y^+ A_{i,j+2}^z}{\Delta y},\frac{\Delta_y^+ A_{i,j+1}^z}{\Delta y},\frac{\Delta_y^+ A_{i,j}^z}{\Delta y},\frac{\Delta_y^+ A_{i,j-1}^z}{\Delta y},\frac{\Delta_y^+ A_{i,j-2}^z}{\Delta y} \right),  \\[5pt]    
    \partial_y A_{i,j}^{z-} = \Phi_{\mathrm{WENO5}} \left( \frac{\Delta_y^+ A_{i,j-3}^z}{\Delta y},\frac{\Delta_y^+ A_{i,j-2}^z}{\Delta y},\frac{\Delta_y^+ A_{i,j-1}^z}{\Delta y},\frac{\Delta_y^+ A_{i,j}^z}{\Delta y},\frac{\Delta_y^+ A_{i,j+1}^z}{\Delta y} \right),  
\label{eq:HJ_WENO}
\end{aligned}
\end{equation}

\noindent where $\Delta_x^+ A_{i,j}^z := A_{i+1,j}^z - A_{i,j}^z$ and $\Delta_y^+ A_{i,j}^z := A_{i,j+1}^z - A_{i,j}^z$. The reconstruction operator $\Phi_{\mathrm{WENO}}$ uses the same third-, fifth-, seventh-, and ninth-order formulations as the base scheme. The main difference between Eq. \eqref{eq:Base_WENO} and Eq. \eqref{eq:HJ_WENO} is that the reconstruction is applied to the derivatives of the magnetic vector potential $A^z$, rather than to the physical fluxes at grid points. This formulation allows us to control unphysical oscillations in the derivatives of the vector potential, rather than in $A^z$ itself. This distinction is important because the magnetic field is obtained from the curl of the vector potential, $\mathbf{B}=\nabla\times\mathbf{A}$.

While the two-dimensional formulation can be expressed as a scalar Hamilton–Jacobi equation, the three-dimensional magnetic vector potential system given by Eqs.~\eqref{eqn:3D_Vector_Potential}--\eqref{eqn:3D_Vector_Potential_Coefficients} is only weakly hyperbolic \cite{helzel_unstaggered_2011}. To control unphysical oscillations in this formulation, we introduce explicit numerical resistivity through component-wise diffusion terms, with coefficients determined by smoothness indicators. These terms provide additional dissipation near non-smooth features while preserving high-order accuracy in smooth regions. Along a given direction, artificial resistivity is added to the right-hand side of Eq. \eqref{eqn:3D_Vector_Potential} such that

\begin{equation}
\begin{aligned}
    \partial_t A^x - u^y \partial_x A^y - u^z \partial_x A^z + u^y \partial_y A^x + u^z 
    \partial_z A^x = \varepsilon_1 \partial_x^2 A^x, \\[5pt]
    \partial_t A^y - u^x \partial_y A^x - u^z \partial_y A^z + u^x \partial_x A^y + u^z 
    \partial_z A^y = \varepsilon_2 \partial_y^2 A^y, \\[5pt]
    \partial_t A^z - u^x \partial_z A^x - u^y \partial_z A^y + u^x \partial_x A^z + u^y 
    \partial_y A^z = \varepsilon_3 \partial_z^2 A^z,
\end{aligned}
\end{equation}

\noindent where the artificial resistivity $\varepsilon_1$ is defined as:

\begin{equation}
    \varepsilon_1 = 2 \nu \gamma^1 \frac{\Delta x^2}{\delta + \Delta t}.
    \label{eqn:resistivity}
\end{equation}

\noindent Here $0 \leq \delta \ll 1$ is a small parameter that can be set to ensure $\varepsilon_1$ remains bounded as $\Delta t \rightarrow 0^+$, $\gamma^1$ is the smoothness indicator of $A^x$, and $\nu \in [0, 0.5]$ is a constant used to control the magnitude of the artificial resistivity. In our work we set $\nu = 0.1$. Because $\Delta t$ and $\Delta x$ have the same order of magnitude for all of the problems considered in this work, we choose to set $\delta = 0$. The smoothness indicator $\gamma^1$ is computed as: 

\begin{equation}
    \gamma_{i,j,k}^1 = \left| \frac{a^-}{a^- + a^+} - \frac{1}{2} \right|,
\end{equation}

\noindent where

\begin{equation}
    a^- = \left\{ \epsilon + \left( \Delta x \partial_x A_{i,j,k}^{x-} 
    \right)^2 \right\}^{-2} 
    \qquad \text{and} \qquad  
    a^+ = \left\{ \epsilon + \left( \Delta x \partial_x A_{i,j,k}^{x+} 
    \right)^2 \right\}^{-2}. 
\end{equation}

\noindent The parameter $\epsilon$ is introduced to avoid division by zero and is in practice taken to be $\epsilon = 10^{-8}$ \cite{helzel_unstaggered_2011, christlieb_finite_2014}. $\partial_x A_{i,j,k}^{x-}$ and $\partial_x A_{i,j,k}^{x+}$ denote the one-sided derivative approximations on the negative and positive \textsc{WENO} stencils, respectively. The smoothness indicator $\gamma^1$ is designed such that spurious oscillations are avoided in the derivatives of $A^x$ when $A^x$ is non-smooth. Likewise, it ensures high order accuracy of the scheme when $A^x$ is smooth. The coefficients $\varepsilon_2$ and $\varepsilon_3$ are defined analogously for $A^y$ and $A^z$, using the corresponding coordinate directions. Our unsplit semi-discrete form for the full $A^x$ evolution equation is given as:

\begin{equation}
\begin{split}
\frac{dA_{i,j,k}^x(t)}{dt} = 
    & - \frac{u_{i,j,k}^y}{2} \left( \partial_y A_{i,j,k}^{x+} + \partial_y A_{i,j,k}^{x-} \right) - \frac{u_{i,j,k}^z}{2} \left( \partial_z A_{i,j,k}^{x+} + \partial_z A_{i,j,k}^{x-} \right)  \\[10pt]
    & + \frac{\alpha^2}{2} \left( \partial_y A_{i,j,k}^{x+} - \partial_y A_{i,j,k}^{x-} \right) +
    \frac{\alpha^3}{2} \left( \partial_z A_{i,j,k}^{x+} - \partial_z A_{i,j,k}^{x-} \right) \\[10pt]
    &  + \frac{u_{i,j,k}^y}{2} \left( \partial_x A_{i,j,k}^{y+} + \partial_x A_{i,j,k}^{y-} \right) + \frac{u_{i,j,k}^z}{2} \left( \partial_x A_{i,j,k}^{z+} + \partial_x A_{i,j,k}^{z-} \right)   \\[10pt]
    & + 2 \nu \gamma^1 \left( \frac{A_{i-1,j,k}^x - 2 A_{i,j,k}^x + A_{i+1,j,k}^x}{\delta + \Delta t}\right),  
\end{split}
\end{equation}

\noindent where

\begin{equation}
    \alpha^2 = \max_{i,j,k} \left| u_{i,j,k}^y \right| \qquad \text{and} \qquad  \alpha^3 = \max_{i,j,k} \left| u_{i,j,k}^z \right|. \\[10pt]
\end{equation}

\noindent The Lax--Friedrichs coefficients $\alpha^2$ and $\alpha^3$ are defined as the maximum absolute velocities over the local stencils in the $y$- and $z$-directions, respectively. Together, the \textsc{WENO} reconstruction and artificial resistivity define the spatial discretization operator $\mathcal{H}$ for the magnetic vector potential in three dimensions. The updated magnetic vector potential is then used in Step 2 of the UCT procedure to reconstruct the magnetic field through its discrete curl, thereby preserving the discrete divergence-free constraint up to numerical precision.

\subsection{Discrete Curl and Divergence-Free Magnetic Field} \label{subsection:DiscreteCurl}

During each stage of the UCT algorithm, the magnetic field is reconstructed by applying a discrete curl operator to the updated magnetic vector potential, as described in Step 2 of Section \ref{subsection:UCT}. The discrete curl must satisfy two requirements: it should approximate the continuous curl with high-order accuracy and preserve the discrete divergence-free constraint. The latter requires compatible discrete curl and divergence operators such that the discrete divergence of the reconstructed magnetic field vanishes to machine precision. We construct the curl operator using centered finite differences whose formal order of accuracy is one order lower than that of the corresponding \textsc{WENO} reconstruction. Specifically, the third-, fifth-, seventh-, and ninth-order schemes use second-, fourth-, sixth-, and eighth-order finite-difference approximations, respectively. We describe the construction below, using the fifth-order scheme as an example. We first define the discrete curl component-wise as:

\begin{equation}
\begin{aligned}
    B_{i,j,k}^x := D_{i,j,k}^y A^z - D_{i,j,k}^z A^y,  \\
    B_{i,j,k}^y := D_{i,j,k}^z A^x - D_{i,j,k}^x A^z,  \\
    B_{i,j,k}^z := D_{i,j,k}^x A^y - D_{i,j,k}^y A^x, \\
\end{aligned}
\end{equation}

\noindent where $D^x$, $D^y$, and $D^z$ denote discrete approximations to the partial derivatives $\partial_x$, $\partial_y$, and $\partial_z$, respectively. For the fifth-order scheme, we approximate the spatial derivatives using the following fourth-order centered finite differences:

\begin{equation}
\begin{aligned}
    D_{i,j,k}^x A := \frac{1}{12 \Delta x}(A_{i-2,j,k} - 8 A_{i-1,j,k} + 8 A_{i+1,j,k} - A_{i+2,j,k}),  \\
    D_{i,j,k}^y A := \frac{1}{12 \Delta y}(A_{i,j-2,k} - 8 A_{i,j-1,k} + 8 A_{i,j+1,k} - A_{i,j+2,k}), \\
    D_{i,j,k}^z A := \frac{1}{12 \Delta z}(A_{i,j,k-2} - 8 A_{i,j,k-1} + 8 A_{i,j,k+1} - A_{i,j,k+2}).  
\end{aligned}
\end{equation}

\noindent The discrete curl is constructed so that the resulting magnetic field satisfies the discrete divergence-free constraint to machine precision, provided the discrete derivative operators commute and are implemented consistently. The same approach is used for the third-, seventh-, and ninth-order schemes, with second-, sixth-, and eighth-order centered finite-difference approximations, respectively.

\section{Numerical Tests} \label{section:Numerical Tests}

In this section, we present a selection of 1D, 2D, and 3D test problems used in the development and verification of \textsc{Spartha} for both hydrodynamics and MHD\footnote{All simulations were performed using double-precision floating-point arithmetic on three computing platforms: Tuolumne at Lawrence Livermore National Laboratory (LLNL), and the AMD20 and AMD20-V100 partitions at Michigan State University's High Performance Computing Center (HPCC). The simulations used the \textsc{AthenaPK} and \textsc{Spartha} codes at Git commits \texttt{[3114d4e]} and \texttt{[6e7e3d9]}, respectively.}. These tests provide a range of problems for assessing the behavior of the different \textsc{WENO} reconstruction methods. In general, the higher-order reconstructions capture finer-scale features at a given grid resolution, while the lower-order methods exhibit greater numerical dissipation. The numerical solutions exhibit the expected convergence behavior, with the third-, fifth-, seventh-, and ninth-order reconstructions achieving their respective formal orders of accuracy in smooth regions. For the computation of the nonlinear \textsc{WENO} weights, we use $p=2$ for the third- and fifth-order reconstructions and $p=4$ for the seventh- and ninth-order reconstructions. The choice of $p$ affects the distribution of the nonlinear weights among the candidate stencils in relation to their smoothness indicators \cite{jiang_efficient_1996, liu_weighted_1994}. The regularization parameter $\epsilon$, which is included in the computation of the nonlinear weights, is set to $10^{-26}$ for all reconstruction orders. These parameter values are held fixed across all simulations. Unless otherwise stated, simulations use SSP-RK3 time integration with a Courant number of 0.1.

\subsection{Shu--Osher}\label{subsection:1DShuOsher}

\begin{figure}
    \centering
    \includegraphics[width=\textwidth]{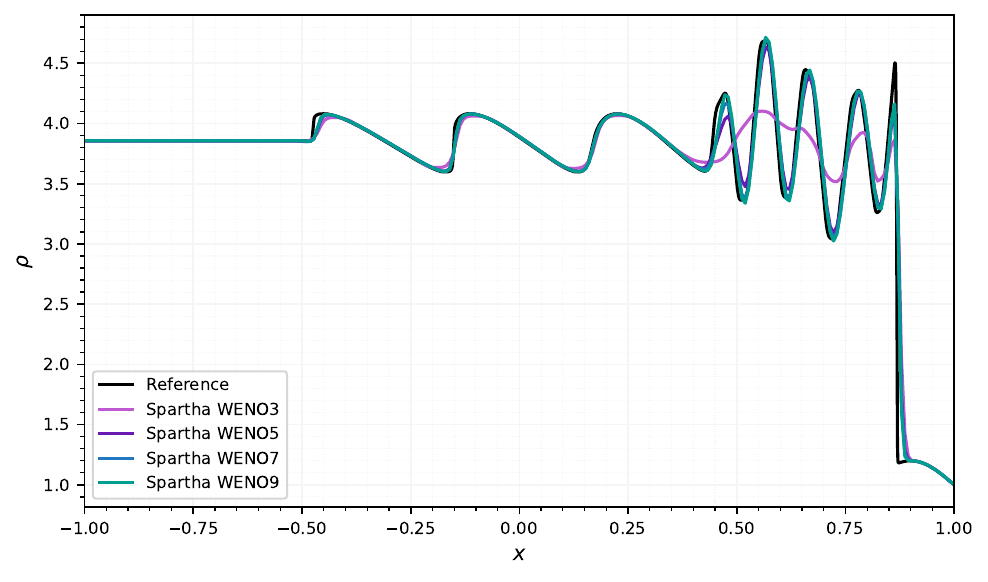}
    \caption{Density profile for the Shu--Osher shock tube at $t=0.47$. The figure compares \textsc{Spartha} solutions obtained using third-, fifth-, seventh-, and ninth-order \textsc{WENO} reconstructions on a low-resolution grid of $256$ points against a high-resolution reference solution computed with fifth-order \textsc{WENO} in \textsc{Spartha} on a $2{,}048$-point grid (black solid line).}
    \label{fig:1D-ShuOsher}
\end{figure}

The first verification  test problem is the hydrodynamic, fully nonlinear Shu--Osher shock tube \cite{shu_efficient_1989}.  This problem tests the ability of the reconstruction methods to capture the interaction of a strong shock with smooth, sinusoidally varying flow. The initial conditions consist of a shock front located at $x=-0.8$, propagating into a background medium with a sinusoidally varying density profile. The problem is defined on the domain $x\in[-1,1]$, with zero-gradient (outflow) boundary conditions imposed at both ends and an adiabatic index of $\gamma=1.4$. The corresponding initial conditions are given by:

\begin{equation}
(\rho, u^x, u^y, u^z, p) = 
\begin{cases}
(3.857143,\; 2.629369,\; 0.0,\; 0.0,\; 10.33333)
& x < -0.8, \\[5pt]
(1.0 + 0.2 \sin(5 \pi x),\; 0.0,\; 0.0,\; 0.0,\; 1.0)
& x > -0.8.
\end{cases}
\label{eq:1D-Shu-Osher-IC}
\end{equation}

Figure \ref{fig:1D-ShuOsher} compares \textsc{Spartha} solutions obtained using third-, fifth-, seventh-, and ninth-order \textsc{WENO} reconstructions on a 256-point grid. The black solid line shows a high-resolution reference solution computed with fifth-order \textsc{WENO} reconstruction in \textsc{Spartha} on a 2,048-point grid. All solutions are shown at $t=0.47$. While all reconstruction orders capture the large-scale features of the solution, differences become more apparent in the short-wavelength density fluctuations. The lower-order methods exhibit greater numerical dissipation, resulting in a more pronounced attenuation of these fine-scale structures. In contrast, the higher-order reconstructions better preserve the small-scale features of the density profile, particularly in regions where the density varies rapidly over only a few grid points.

\Needspace{5\baselineskip}

\subsection{Brio--Wu}\label{subsection:1DBrioWu}

The Brio $\&$ Wu shock tube \cite{brio_upwind_1988} is an MHD extension of Sod's shock tube problem in hydrodynamics \cite{sod_survey_1978}. This test provides a stringent assessment of an MHD solver's ability to capture the propagation and interaction of multiple wave modes, including fast and slow magnetosonic waves, a contact discontinuity, and a compound wave. The latter consists of a nonlinear combination of a shock wave and a rarefaction wave that propagate together at the same speed. The solution is computed in the domain $x\in[0,1]$, with outflow boundary conditions imposed at both ends and an adiabatic index of $\gamma=2$. All simulations are performed using $1{,}024$ grid points. The initial conditions are specified by the following primitive variables in the left and right states:

\begin{equation}
(\rho, u^x, u^y, u^z, p, B^x, B^y, B^z ) = 
\begin{cases}
(1.0,\; -0.4,\; 0.0,\; 0.0,\; 1.0,\; 0.75,\; 1.0,\; 0.0)
& x < 0.5, \\[5pt]
(0.125,\; -0.4,\; 0.0,\; 0.0,\; 0.1,\; 0.75,\; -1.0,\; 0.0)
& x > 0.5.
\end{cases}
\label{eq:1D-Brio-Wu-IC}
\end{equation}

\begin{figure}
\centering
    \includegraphics[width=\textwidth]{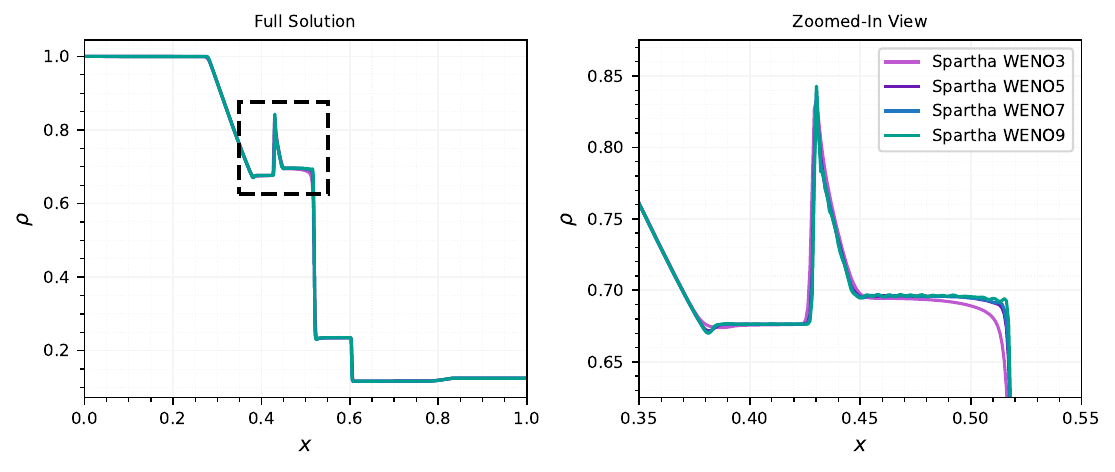}
    \caption{Density profiles for the 1D Brio--Wu shock tube at $t=0.1$, computed with \textsc{Spartha} using third-, fifth-, seventh-, and ninth-order \textsc{WENO} reconstructions on a $1{,}024$-point grid. The left panel shows the full solution, while the right panel provides a zoomed-in view of the slow compound wave over $x\in[0.35,0.55]$ and $y \in [0.625, 0.875]$.}
    \label{fig:1D-Brio-Wu}
\end{figure}

Figure \ref{fig:1D-Brio-Wu} shows the density at $t = 0.1$ for \textsc{Spartha} third-, fifth-, seventh-, and ninth-order \textsc{WENO} reconstructions. From left to right, the solution consists of a fast rarefaction, a slow compound wave, a contact discontinuity, a slow shock, and a fast rarefaction. The left panel displays the full solution, while the right panel shows a zoomed-in view around the slow compound wave over $x \in [0.35, 0.55]$ and $y \in [0.625, 0.875]$. Increasing the reconstruction order systematically sharpens the resolved wave structure, consistent with reduced numerical dissipation. The ninth-order scheme, however, exhibits mildly enhanced oscillations near steep gradients, consistent with reduced nonlinear dissipation and the heightened sensitivity of the \textsc{WENO} weights in the presence of strong discontinuities. 

\Needspace{5\baselineskip}

\subsection{Smooth Alfvén Wave}\label{subsection:SmoothAlfvén}

The circularly polarized Alfvén wave problem is an exact solution of the nonlinear MHD equations \cite{toth_b0_2000}. We use this test problem to verify the order of convergence for our different \textsc{WENO} reconstruction methods. The analytic solution consists of a sinusoidal wave propagating at a constant speed along the direction $\mathbf{n} = (\cos \phi, \sin \phi, 0)$, where $\phi = \arctan(0.5)$. The computational domain is chosen as $(x, y) \in [0, (\cos \phi)^{-1}] \times [0, (\sin \phi)^{-1}]$, such that the wave completes one full period along the direction of propagation. Periodic boundary conditions are applied to the MHD variables in both directions. The initial conditions are given as:

\begin{equation}
  \begin{aligned}
\rho &= 1.0, & u_{\parallel} &= 0.0, &
u_{\perp} = B_{\perp} &= \epsilon \sin[2\pi(x\cos\phi + y\sin\phi)], \\
p    &= 0.1, & B_{\parallel} &= 1.0, &
u_z = B_z &= \epsilon \cos[2\pi(x\cos\phi + y\sin\phi)].
\end{aligned}    
\end{equation}

\noindent where $\epsilon = 0.1$. The corresponding magnetic vector potential is given by:

\begin{equation}
    A^z = \frac{\epsilon}{2\pi}\cos[2\pi(x\cos\phi+y\sin\phi)]
+B_{\parallel}(y\cos\phi-x\sin\phi).
\end{equation}

Although the magnetic field is time-dependent, its spatial average, $\langle \mathbf{B} \rangle$, remains constant in time. Consequently, the magnetic potential consists of a linear, time-independent contribution associated with the background magnetic field and a periodic contribution associated with the propagating Alfvén wave. Periodic boundary conditions are applied to the periodic part of the magnetic potential, while the linear part is handled using linear extrapolation, which is exact in this case.

\begin{figure}
    \centering
    \includegraphics[width=\textwidth]{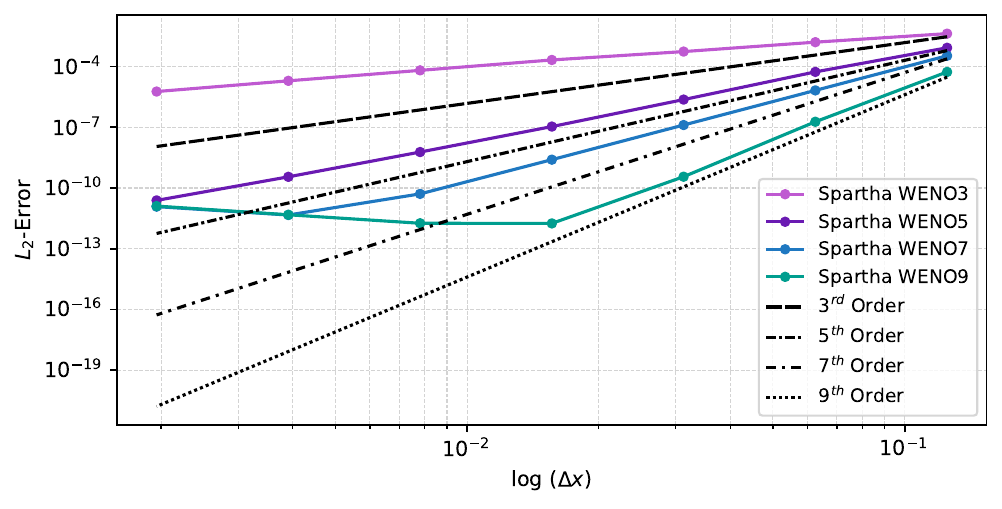}
    \caption{Convergence of the $L_2$ error in $|\mathbf{B}|^2$ for the circularly polarized Alfvén wave. All of the numerical solutions converge at the expected rates for each reconstruction order, as indicated by the black dashed lines. The seventh- and ninth-order methods flatten at $\sim 10^{-12}$, as the errors approach the machine-precision limit of double-precision arithmetic. Without this limitation, the errors would be expected to continue decreasing along the predicted convergence trends, reaching values well below $10^{-16}$.}
    \label{fig:2D-Convergence}
\end{figure}

The background magnetic field and density are both normalized to unity, giving an Alfvén speed of $v_A = 1$  and a corresponding wave period of $T = 1$. Over this interval, the wave completes one full cycle and returns to its initial state. We evolve each simulation over this period and evaluate the $L_2$-error in $|\mathbf{B}|^2$ at the final time, as shown in Figure \ref{fig:2D-Convergence}. To assess the convergence properties of each reconstruction method, simulations are performed on a sequence of grids with $N\times 2N$ cells, where $N$ is successively doubled from $8$ to $512$. All simulations use an adiabatic index of $\gamma=5/3$, a smaller Courant number of $0.01$, and a fourth-order SSP-RK time integrator \cite{ketcheson_rungekutta_2010}. A smaller Courant number and a higher-order time integrator are used to minimize temporal errors and ensure reliable convergence measurements, particularly when employing the seventh- and ninth-order \textsc{WENO} schemes.

The convergence results are consistent with the expected behavior of the different \textsc{WENO} formulations. The third-order reconstruction exhibits approximately second-order convergence, consistent with the known suboptimal convergence behavior of standard third-order \textsc{WENO} schemes \cite{christlieb_order_2023}. In contrast, the fifth-order reconstruction achieves approximately fifth-order accuracy, with the slightly reduced convergence rate likely attributable to the fourth-order central finite-difference approximation used for the curl operator in the magnetic-field correction step in Eq. \eqref{eqn:B_equal_nabla_times_A}. The seventh-order reconstruction exhibits a convergence rate approaching sixth order, consistent with the suboptimal convergence behavior observed for the third-order formulation. The ninth-order reconstruction, in contrast, achieves approximately ninth-order convergence. For the seventh- and ninth-order reconstructions, the convergence curves flatten at $L_2$-errors of $\sim 10^{-12}$ on the finest grids. This behavior is expected as the errors approach the numerical precision floor associated with double-precision arithmetic. In the absence of this limitation, the predicted convergence trends indicate that the errors would continue to decrease well below $10^{-16}$, reaching approximately $10^{-19}$ for the ninth-order reconstruction. Thus, the flattening of the convergence curves reflects numerical precision limitations rather than a loss of the expected convergence behavior of the schemes.

\subsection{Symmetric Implosion}\label{subsection:Implosion}

\begin{figure}
    \centering
    \includegraphics[width=\textwidth]{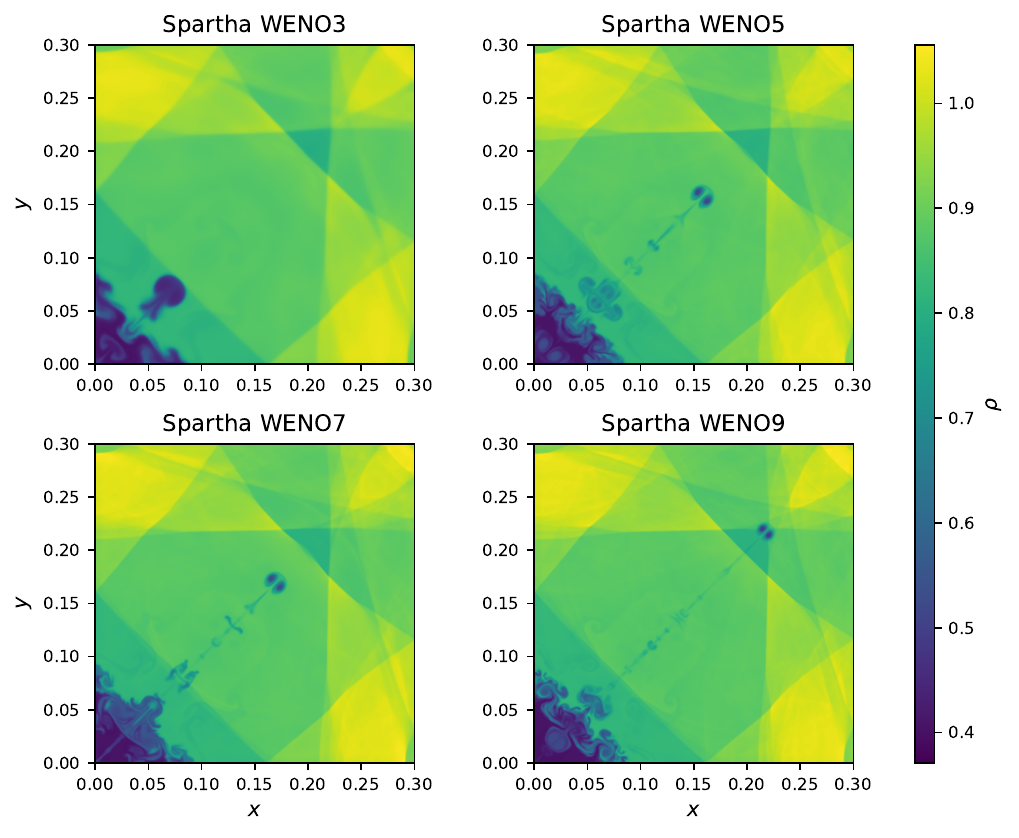}
    \caption{Density for the oblique shock wave test at $t=2.5$, computed with \textsc{Spartha} using third-, fifth-, seventh-, and ninth-order \textsc{WENO} reconstructions. All cases preserve symmetry about the diagonal $x=y$, while the extent of the jet along the diagonal increases with reconstruction order.}
    \label{fig:2D-Implosion}
\end{figure}

Next, we consider the oblique shock wave test of Liska and Wendroff \cite{liska_comparison_2003} to assess the ability of the numerical schemes to preserve symmetry. This test problem consists of initial states identical to those of the Sod shock tube problem, separated by a discontinuity inclined at $45^\circ$. The problem is evolved on a $512\times512$ grid in the two-dimensional domain $(x,y)\in[0, 0.3]\times[0, 0.3]$ with reflecting boundary conditions on all boundaries. The discontinuity is initially located along $x+y=0.15$, dividing the domain into an interior diamond with $\rho_i = 0.125$ and $p_i = 0.14$ and an exterior region with $\rho_e = 1.0$ and $p_e = 1.0$. The initial velocity is zero everywhere, and an ideal gas equation of state $\gamma = 1.4$ is used.

The resulting oblique shock propagates toward the lower-left corner, while a rarefaction wave propagates in the opposite direction. As the flow evolves, jets form along the left and bottom boundaries and propagate toward the origin. Upon reaching the origin, the jets interact and produce a jet along the diagonal $x=y$. Figure \ref{fig:2D-Implosion} shows the density at $t=2.5$ for each reconstruction order. The symmetry of the solution with respect to the $x=y$ diagonal is exactly preserved in all cases. Furthermore, increasing the reconstruction order reduces numerical dissipation, allowing the jet along the diagonal to propagate farther into the domain with less attenuation while retaining a sharper, more clearly defined structure. This comparison illustrates how differences in numerical dissipation affect the development and propagation of prominent flow features.

\subsection{Cloud--Shock Interaction}\label{subsection:CloudShock}

\begin{figure}
    \centering
    \includegraphics[width=\textwidth]{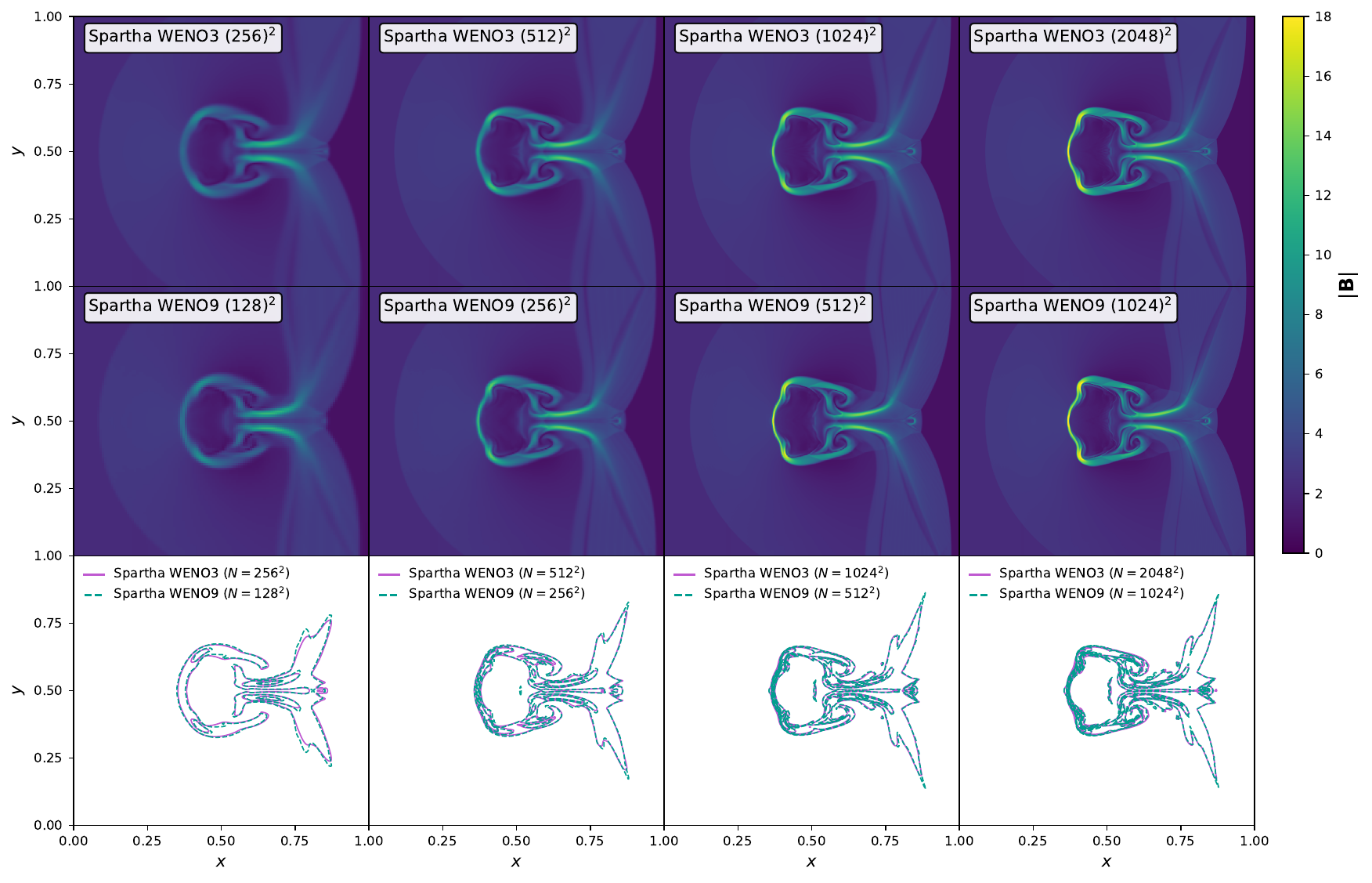}
    \caption{Magnetic-field magnitude, $|\mathbf{B}|$, for the cloud--shock interaction at $t=0.06$, obtained with \textsc{Spartha} using third-order (top row) and ninth-order (middle row) \textsc{WENO} reconstruction. From left to right, the third-order simulations are shown at resolutions of $256^2$, $512^2$, $1{,}024^2$, and $2{,}048^2$, while the ninth-order simulations are shown at $128^2$, $256^2$, $512^2$, and $1{,}024^2$. The bottom row compares the corresponding solutions using magnetic-field contours, with solid and dashed lines representing the third- and ninth-order reconstructions, respectively.}
    \label{fig:Cloud-Shock-B-Grid_Res}
\end{figure}

Next, we present the results of a cloud--shock interaction, in which a strong shock propagates into a high-density cloud initially at rest in the surrounding medium. The computation domain is $(x,y)\in[0, 1]\times[0, 1]$, discretized on a $512\times512$ grid with outflow boundary conditions on all sides. We assume an ideal gas equation of state with $\gamma = 5/3$. The initial conditions define a shock located at $x = 0.05$, with the left and right states given by:
 
\begin{equation}
(\rho, u^x, u^y, u^z, p, B^x, B^y, B^z ) = 
\begin{cases}
(3.86859,\; 11.2536,\; 0,\; 0,\; 167.345,\; 0,\; 2.1826182,\; -2.1826182)
& x < 0.05, \\[5pt]
(1,\; 0,\; 0,\; 0,\; 1,\; 0,\; 0.56418958,\; 0.56418958)
& x > 0.05.
\end{cases}
\\[10pt]
\label{eq:2D-Cloud-Shock-IC}
\end{equation}

\noindent and a circular cloud of density $\rho = 10$ and radius $r = 0.15$ centered at $(x, y) = [0.25, 0.5]$. The cloud is initially at rest and in pressure equilibrium with the surrounding ambient medium. Its initial magnetic field is identical to that of the unshocked ambient medium, given by $\mathbf{B} = (0, 0.56418958, 0.56418958)$. The initial magnetic potential, which is used to initialize the in-plane magnetic field, is given by: 

\begin{equation}
A^z = 
\begin{cases}
-2.1826182(x-0.05),
& x < 0.05, \\[5pt]
-0.56418958(x-0.05)
& x > 0.05.
\end{cases}
\\[10pt]
\label{eq:2D-Cloud-Shock-Mag-Pot}
\end{equation}

During the evolution, the magnetized shock propagates to the right while the high-density cloud moves supersonically into the shock front. By the final time, $t=0.06$, the shock has fully traversed the cloud, producing the characteristic mushroom-like structure. Figure \ref{fig:Cloud-Shock-B-Grid_Res} compares the magnetic-field magnitude, $|\mathbf{B}|$, obtained with \textsc{Spartha} using third-order (top row) and ninth-order (middle row) \textsc{WENO} reconstruction at different grid resolutions. From left to right, the resolutions are $256^2$, $512^2$, $1{,}024^2$, and $2{,}048^2$ for the third-order reconstruction, and $128^2$, $256^2$, $512^2$, and $1{,}024^2$ for the ninth-order reconstruction. The bottom row overlays contours of $|\mathbf{B}|$ from the corresponding simulations, with solid lines representing the third-order reconstruction and dashed lines representing the ninth-order reconstruction. Each column compares simulations whose grid resolutions differ by a factor of two in each spatial dimension. These comparisons demonstrate the increased effective resolution achieved with higher-order reconstruction. In particular, the ninth-order method captures magnetic-field structures comparable to those obtained with the third-order method using twice the grid resolution in each spatial dimension. This indicates that the higher-order reconstruction can achieve a similar level of detail with substantially fewer grid cells, reducing the computational resolution required to capture fine-scale structure.

\subsection{Orszag--Tang Vortex}\label{subsection:3DOrszagTang}

\begin{figure}
    \centering
    \includegraphics[width=\textwidth]{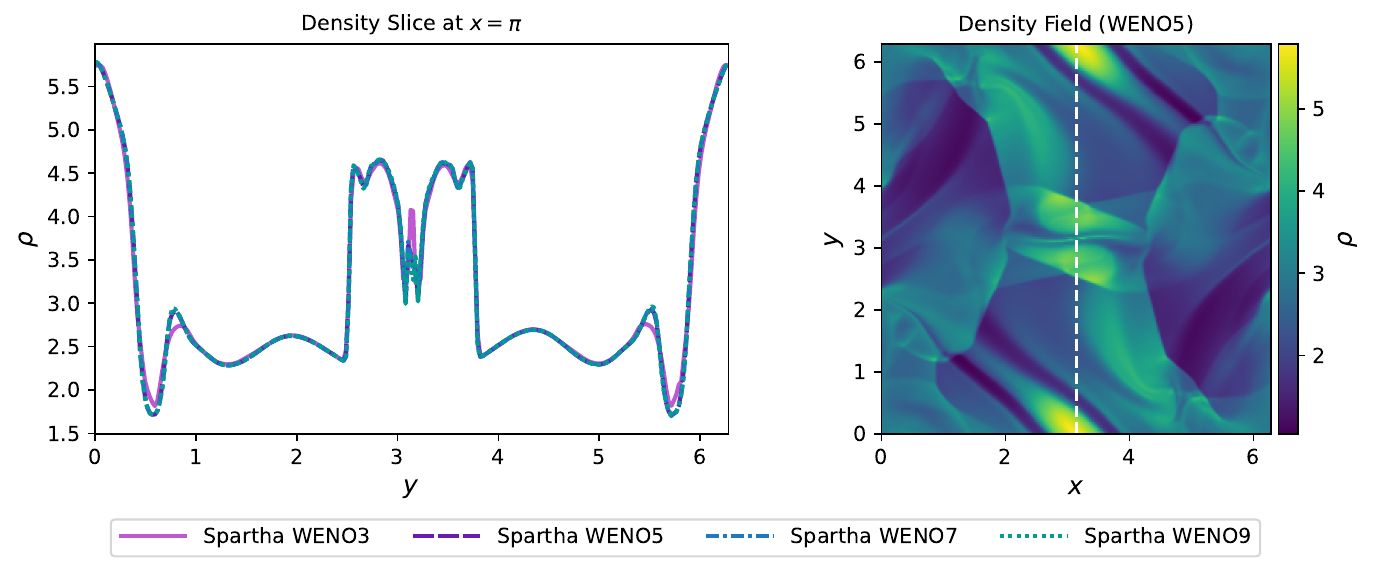}
    \caption{Density distribution for the 3D Orszag--Tang vortex at $z=\pi$ and $t=3$. The left panel compares one-dimensional density profiles along the $y$-direction at $x=\pi$ for the third-, fifth-, seventh-, and ninth-order \textsc{WENO} reconstructions. The right panel shows the corresponding two-dimensional density distribution for the fifth-order \textsc{WENO} reconstruction, with the white dashed line indicating the location of the one-dimensional slice shown in the left panel.}
    \label{fig:3D-Orszag-Tang}
\end{figure}

As a final test, we consider the three-dimensional extension of the Orszag--Tang vortex \cite{orszag_small-scale_1979}, a standard two-dimensional MHD problem widely used to assess the robustness of numerical schemes for compressible MHD \cite{toth_b0_2000, stone_athena_2008}. Originally introduced in the context of incompressible MHD, the Orszag--Tang vortex has become a standard benchmark because its smooth initial conditions evolve into a complex flow containing multiple interacting shock structures and turbulent dynamics. Following Helzel et al. \cite{helzel_unstaggered_2011}, we extend the problem to three dimensions by adding a small vertical perturbation to the initial velocity field. The resulting turbulent flow provides a stringent test of the ability of the numerical method to resolve interacting MHD shocks while maintaining strict suppression of magnetic monopoles (see, e.g., \cite{rossmanith_unstaggered_2006}). The initial conditions are given as:

\begin{equation}
\begin{aligned}
\rho &= \gamma^2, \qquad  p = \gamma, \\
\mathbf{u} &= \big(-(1 + \epsilon \sin z)\sin y,\ (1 + \epsilon \sin z)\sin x,\ \epsilon \sin z\big), \\
\mathbf{B} &= (-\sin y,\ \sin(2x),\ 0),  \\
\mathbf{A} &= (0,\ 0,\ \cos y + \frac{1}{2}\cos(2x)),
\end{aligned}
\end{equation}

\noindent where $\epsilon = 0.2$. The computational domain consists of a uniform $256^3$ grid covering the cube $[0, 2 \pi]^3$, with periodic boundary conditions applied in all three directions and an adiabatic index of $\gamma = 5/3$. A slice of this solution in the xy-plane at $z = \pi$, $t = 3$ is shown in Figure \ref{fig:3D-Orszag-Tang}. For this problem, the artificial resistivity defined in Eq. \eqref{eqn:resistivity} is modified to better accommodate the stronger shocks present in the Orszag--Tang vortex. Specifically, we adopt the modified definition:

\begin{equation}
    \varepsilon_1 = \nu\frac{\Delta x^2}{\delta+\Delta t},
\end{equation}

\noindent with $\nu=0.05$. The original artificial resistivity prescription led to numerical instabilities due to insufficient dissipation in certain regions. We therefore remove the smoothness indicator $\gamma^1$ to prevent the artificial resistivity from being locally suppressed. The prefactor of 2 is also removed to avoid excessive resistive damping and maintain an appropriate level of dissipation.

The density profiles obtained using the four reconstruction methods exhibit overall good agreement. The third-order \textsc{WENO} reconstruction exhibits minor deviations, with slightly lower peak densities in some regions and a higher peak near the center of the domain. In contrast, the fifth-, seventh-, and ninth-order \textsc{WENO} reconstructions produce nearly indistinguishable one-dimensional slices, with their profiles largely overlapping across the domain. Despite these minor differences, all four methods capture the complex shock and vortex structures characteristic of the Orszag--Tang vortex, demonstrating generally consistent results across the different reconstruction orders. 

However, the symmetry of the initial conditions limits the development of multiple interacting and converging waves, while the relatively short evolution time restricts the development of more complex turbulent behavior. Thus, while the Orszag--Tang vortex provides a useful test of the methods' ability to capture complex MHD flow structures, it offers only a limited assessment of their performance in more developed turbulent regimes. To further investigate the behavior of the different reconstruction methods in such flows, we consider subsonic and nearly incompressible turbulence in the following section.

\section{Magnetohydrodynamic Turbulence} \label{section:MHDTurbulence}

We investigate forced, nearly isothermal MHD turbulence using six numerical configurations across two Mach number regimes. These include a subsonic regime with root-mean-square (r.m.s.) sonic Mach number $M_s \approx 0.2$ and a nearly incompressible regime with $M_s \approx 0.02$. These two regimes provide distinct flow conditions, allowing us to examine how differences in numerical formulations and reconstruction orders influence the representation of kinetic and magnetic energy transfer in both weakly compressible and nearly incompressible turbulence.

The six configurations are implemented using two numerical codes, \textsc{Spartha} \cite{spartha} and \textsc{AthenaPK} \cite{parthenon-hpc-labathenapk}. Both are built on the block-structured adaptive mesh refinement (AMR) framework \textsc{Parthenon} \cite{grete_parthenon_2023}, which uses \textsc{Kokkos} \cite{carter_edwards_kokkos_2014} to provide performance portability across different computing architectures. We use \textsc{Spartha} with third-, fifth-, seventh-, and ninth-order \textsc{WENO} reconstruction, and \textsc{AthenaPK} with third- and fifth-order \textsc{WENO} reconstruction and the HLLD Riemann solver. Although both codes share the same underlying framework and employ \textsc{WENO} reconstruction, they differ in their spatial discretization. \textsc{Spartha} employs a high-order finite-difference formulation, whereas \textsc{AthenaPK} uses a second-order finite-volume formulation, with \textsc{WENO} reconstruction providing the interface states supplied to the Riemann solver. The codes also differ in how they enforce the magnetic divergence constraint, Eq. \eqref{eqn:MHD_Involution}. \textsc{AthenaPK} employs hyperbolic divergence cleaning \cite{dedner_hyperbolic_2002}, whereas \textsc{Spartha} maintains the constraint to machine precision using the UCT method described in Section \ref{section:ComputationalFramework}. All simulations discussed in this section use a Courant number of $0.1$ and the SSP-RK3 time-integration scheme \cite{gottlieb_strong_2001}.

All simulations begin with identical initial conditions for the ideal, compressible MHD equations. The computational domain is a periodic cube with side length $L_{\mathrm{box}}=1$ in code units, discretized on a uniform $256^3$ grid. Initially, the plasma is at rest, $\mathbf{u}=0$, with uniform density $\rho=1$ and thermal pressure $p=1$. The initial magnetic field is defined through the vector potential, $\mathbf{B}_0=\nabla\times\mathbf{A}_0$, yielding the sinusoidal magnetic field:



\begin{equation}
    \mathbf{B}_0 = \left( \sqrt{2} b_0 \sin\left(k_z z\right), 0, 0 \right),
\end{equation}

\noindent which has zero net magnetic flux through the domain boundaries. We define $k_z = 2\pi$ and $b_0=0.01$, which gives an initial plasma beta of $\beta_0 \approx 10^6$. We approximate isothermal evolution using an ideal-gas equation of state with adiabatic index $\gamma=1.0001$.

Stationary turbulence is maintained through continuous mechanical forcing, which enters as a source term on the right-hand side of the momentum equation in Eq. \eqref{eqn:MHD_System}. The force density is given by $\mathbf{f} = \rho\mathbf{a}$, where the acceleration field $\mathbf{a}$ is purely solenoidal, satisfying $\nabla \cdot \mathbf{a} = 0$. The acceleration field evolves according to a stochastic Ornstein--Uhlenbeck process \cite{schmidt_numerical_2009, grete_as_2018}. Its spectral profile is inverse-parabolic, with a peak at the forcing wavenumber $k_f=2$.  Throughout this section, we adopt the convention $k = 1/\lambda$ for a given wavelength $\lambda$, rather than the more commonly used definition $k = 2\pi/\lambda$. The driving r.m.s. acceleration is $a = 0.125$ and $a = 0.003$ for $M_s \approx 0.2$ and $M_s \approx 0.02$, respectively. Our analysis focuses on how the numerical method and spatial reconstruction order affect the scale-dependent kinetic and magnetic energy transfer, with particular emphasis on the numerical dissipation introduced by each scheme. We first introduce the shell-to-shell energy transfer formalism used to analyze the simulations in subsection \ref{subsection:EnergyTransfer}. We then compare the numerical configurations in the subsonic and nearly incompressible regimes in subsections \ref{subsection:Subsonic} and \ref{subsection:NearlyIncompressible}, respectively.

\subsection{Energy Transfer in Compressible MHD}\label{subsection:EnergyTransfer}

For a detailed analysis of the energy dynamics, it is important to characterize how energy is redistributed across spatial scales and exchanged between kinetic and magnetic energy reservoirs. A natural approach is to examine these dynamics in Fourier space, where the fields can be decomposed according to their characteristic wavenumbers. We perform this analysis by postprocessing all simulations using the shell-to-shell energy transfer framework of Grete et al. \cite{grete_energy_2017}. This framework extends the shell-to-shell energy transfer formalism of Alexakis et al. \cite{alexakis_shell--shell_2005} to the compressible regime; see also \cite{dar_energy_2001}, \cite{domaradzki_locality_2010}, \cite{mininni_scale_2011}, \cite{verma_energy_2019}, \cite{yang_energy_2019}. To introduce this framework, we first define the Fourier transform of an arbitrary quantity $\phi$ as:

\begin{equation}
     \phi (\mathbf{x}) = \int \widehat{\phi} (\mathbf{k}) e^{i \mathbf{k} \cdot \mathbf{x}} d \mathbf{k}
     \qquad \text{and} \qquad 
     \widehat{\phi} (\mathbf{k}) = \frac{1}{(2\pi)^3} \int \phi (\mathbf{x}) e^{-i \mathbf{k} \cdot \mathbf{x}} d \mathbf{x},
\end{equation}

\noindent where $\phi$ may represent either the velocity field $\mathbf{u}$ or the magnetic field $\mathbf{B}$. To ensure positive definiteness of the energy contributions, we follow Kida and Orszag \cite{kida_energy_1990} and introduce the weighted variables $\mathbf{w} \equiv \sqrt{\rho} \mathbf{u}$ and $\mathbf{B} \equiv \sqrt{\rho} \mathbf{v}_A$. Applying the Fourier transform to the ideal MHD equations, Eq. \eqref{eqn:MHD_System}, expressed in terms of the weighted variables, allows the kinetic and magnetic energy transfer between distinct wavenumbers to be examined.

Rather than examining individual Fourier modes, we are interested in how energy is distributed and transferred across a range of wavenumbers. We therefore group Fourier modes into shells of wavenumber space and define the corresponding shell-filtered quantities in real space as:

\begin{equation}
\phi^K (\mathbf{x}) = \int_K \widehat{\phi} (\textbf{k}) e^{i\mathbf{k} \cdot \mathbf{x}} d \mathbf{k},
\end{equation}

\noindent where the integration over $K$ denotes integration over a shell encompassing a range of Fourier modes. The choice of shell definition determines how spectral features are grouped and can influence the interpretation of energy transfer across scales. Two common choices are linear binning, in which each shell spans a unit interval in wavenumber space, $K \equiv k \in (K - 0.5, K + 0.5]$, and logarithmic binning, in which each shell spans an octave, $K \equiv k \in (K/2, K]$. In our analysis, we employ both linear and logarithmic binning to examine energy transfer across different ranges of wavenumbers. The corresponding individual transfer functions are defined as:

\begin{equation}
\mathcal{T}_{\rm XY}(\mathrm{Q,K}) \qquad \text{with} \qquad \mathrm{X,Y} \in \{\mathrm{U,B}\},
\end{equation}

\noindent where energy is transferred from shell $\mathrm{Q}$ of the energy budget $\mathrm{X}$ to shell $\mathrm{K}$ of the energy budget $\mathrm{Y}$. Here, $\mathrm{U}$ and $\mathrm{B}$ represent the kinetic and magnetic energy budgets, respectively. The energy transfer for kinetic-to-kinetic via advection and compression is given as:

\begin{equation}
\mathcal{T}_{\mathrm{UU}}(\mathrm{Q,K}) = -\int \underbrace{\mathbf{w}^\mathrm{K} \cdot (\mathbf{u} \cdot \nabla)\mathbf{w}^\mathrm{Q}}_{\equiv \mathcal{T}_{\mathrm{UUa}}} + \underbrace{\frac{1}{2}\mathbf{w}^\mathrm{K} \cdot \mathbf{w}^\mathrm{Q} \nabla \cdot \mathbf{u}}_{\equiv \mathcal{T}_{\mathrm{UUc}}} \,\mathrm{d} \mathbf{x}.
\end{equation}

\noindent The corresponding magnetic-to-magnetic transfer via advection and compression is given by:

\begin{equation}
\mathcal{T}_{\mathrm{BB}}(\mathrm{Q,K}) = -\int \underbrace{\mathbf{B}^\mathrm{K} \cdot (\mathbf{u} \cdot \nabla)\mathbf{B}^\mathrm{Q}}_{\equiv \mathcal{T}_{\mathrm{BBa}}} + \underbrace{\frac{1}{2}\mathbf{B}^\mathrm{K} \cdot \mathbf{B}^\mathrm{Q} \nabla \cdot \mathbf{u}}_{\equiv \mathcal{T}_{\mathrm{BBc}}} \,\mathrm{d} \mathbf{x}.
\end{equation}

\noindent The magnetic-to-kinetic (and kinetic-to-magnetic) energy transfer terms via magnetic tension are given as:

\begin{equation}
    \mathcal{T}_{\mathrm{BUT}} (\mathrm{Q,K}) = \int \mathbf{w}^\mathrm{K} \cdot (\mathbf{v}_\mathrm{A} \cdot \nabla) \mathbf{B}^\mathrm{Q} \mathrm{d} \mathbf{x},
\end{equation}

\begin{equation}
    \mathcal{T}_{\mathrm{UBT}} (\mathrm{Q,K}) = \int \mathbf{B}^\mathrm{K} \cdot \nabla \cdot (\mathbf{v}_\mathrm{A} \otimes \mathbf{w}^\mathrm{Q}) \mathrm{d} \mathbf{x},
\end{equation}

\noindent where $\otimes$ denotes a tensor product. The magnetic-to-kinetic (and kinetic-to-magnetic) energy transfer terms via magnetic pressure are given as: 

\begin{equation}
    \mathcal{T}_{\mathrm{BUP}} (\mathrm{Q,K}) = - \int \frac{\mathbf{w}^\mathrm{K}}{2 \sqrt{\rho}} \cdot \nabla (\mathbf{B} \cdot \mathbf{B}^\mathrm{Q}) \mathrm{d} \mathbf{x},
\end{equation}
 
 \begin{equation}
    \mathcal{T}_{\mathrm{UBP}} (\mathrm{Q,K}) = - \int \mathbf{B}^\mathrm{K} \cdot \mathbf{B} \nabla \cdot \left( \frac{\mathbf{w}^\mathrm{Q}}{2 \sqrt{\rho}}\right) \mathrm{d} \mathbf{x}.
\end{equation}
 
\noindent The internal-to-kinetic energy transfer via the pressure gradient is given as: 

\begin{equation}
    \mathcal{T}_{\mathrm{PU}} (\mathrm{Q,K}) = - \int \frac{1}{\sqrt{\rho}} \mathbf{w}^\mathrm{K} \cdot \nabla \mathrm{p}^\mathrm{Q} \mathrm{d} \mathbf{x},
\end{equation}
 
\noindent and the energy input from the mechanical forcing to the kinetic energy budget is given as: 

\begin{equation}
    \mathcal{T}_{\mathrm{FU}} (\mathrm{Q,K}) = - \int \sqrt{\rho} \mathbf{w}^\mathrm{K} \cdot \mathbf{a}^\mathrm{Q} \mathrm{d} \mathbf{x}.
\end{equation}

\noindent Putting all these terms together, the interplay of kinetic and magnetic energies in a shell $\mathrm{K}$ is given by: 

\begin{equation}
\partial_t E_{\mathrm{kin}}^\mathrm{K} = \int \sum_\mathrm{Q} (\mathcal{T}_{\mathrm{UU}} + \mathcal{T}_{\mathrm{BUT}} + \mathcal{T}_{\mathrm{BUP}} + \mathcal{T}_{\mathrm{PU}} + \mathcal{T}_{\mathrm{FU}}) \mathrm{d} \textbf{x} + \mathcal{D}_\mathrm{kin},
\label{eqn:partial_tE_kin^K}
\end{equation}

\begin{equation}
\partial_t E_{\mathrm{mag}}^\mathrm{K} = \int \sum_\mathrm{Q} (\mathcal{T}_{\mathrm{BB}} + \mathcal{T}_{\mathrm{UBT}} + \mathcal{T}_{\mathrm{UBP}}) \mathrm{d} \textbf{x} + \mathcal{D}_\mathrm{mag},
\label{eqn:partial_tE_mag^K}
\end{equation}

\noindent where $\mathcal{D}$ represents the numerical dissipation in the kinetic and magnetic energy. This shell-to-shell energy transfer formalism provides the basis for the following two subsections, where we examine energy transfer in subsonic and nearly incompressible turbulence.
\subsection{Subsonic Regime}\label{subsection:Subsonic}


\begin{figure}
    \centering
    \includegraphics[width=\textwidth]{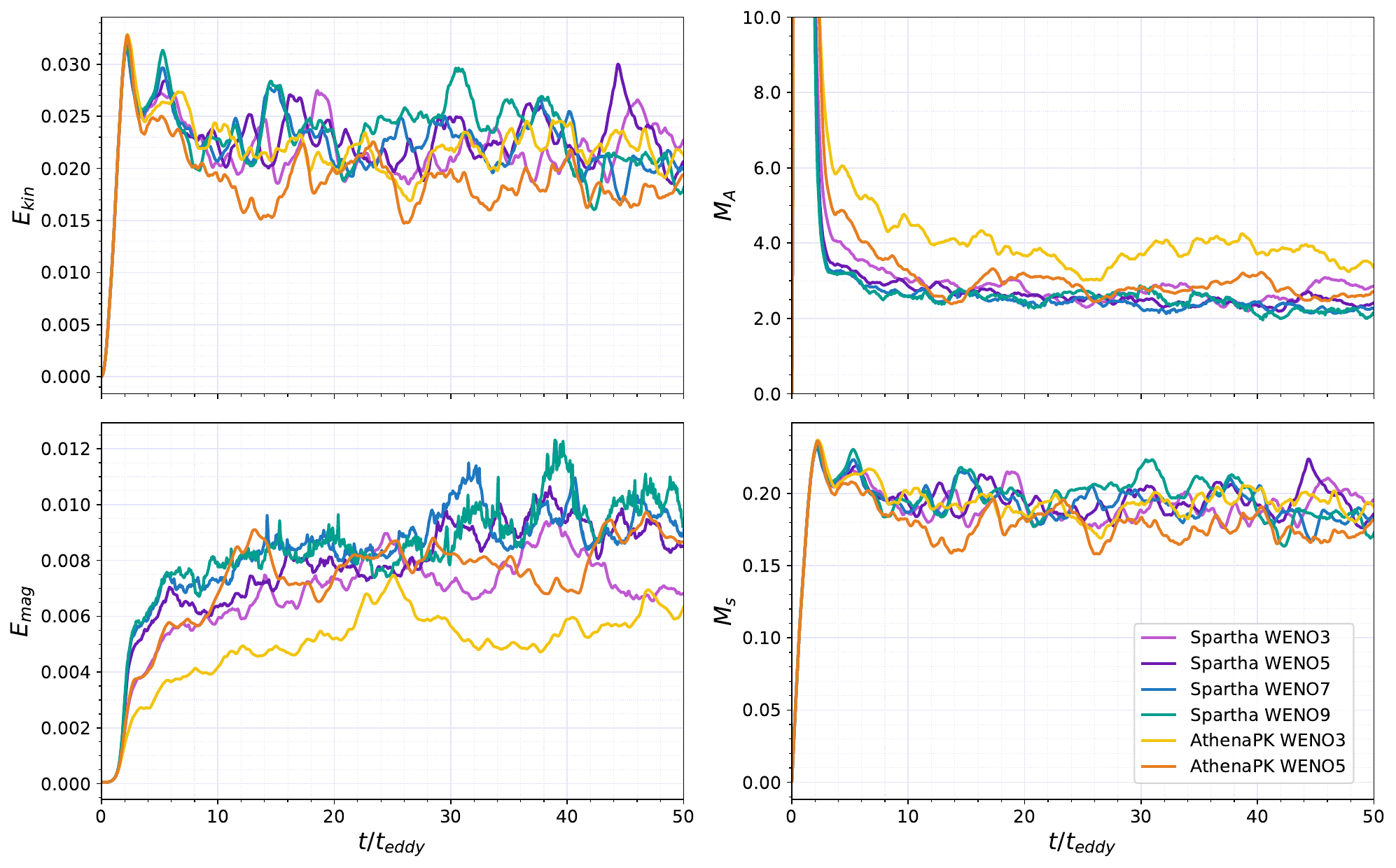}
    \caption{Temporal evolution of the total kinetic energy ($E_{\rm kin}$, top left), total magnetic energy ($E_{\rm mag}$, bottom left), mean Alfvénic Mach number ($M_A$, top right), and mean sonic Mach number ($M_s$, bottom right) for all \textsc{Spartha} and \textsc{AthenaPK} simulations. The magnetic energy exhibits an initial exponential growth phase, followed by a linear growth phase, before reaching saturation. We define the stationary regime as the interval $20 \leq t/t_{\mathrm{eddy}} \leq 50$.}
    \label{fig:Turb-Ms-0.2-Hst}
\end{figure}

We begin our investigation of the influence of numerical formulation and reconstruction order on the properties of subsonic turbulence with a target Mach number of $M_s \approx 0.2$. Figure \ref{fig:Turb-Ms-0.2-Hst} shows the temporal evolution of the total kinetic energy ($E_{\rm kin}$, top left), total magnetic energy ($E_{\rm mag}$, bottom left), mean Alfvénic Mach number ($M_A$, top right), and mean sonic Mach number ($M_s$, bottom right) as functions of eddy turnover time. The kinetic and magnetic energy densities are defined as:

\begin{equation}
    E_{\rm kin}=\frac{1}{2}\rho|\mathbf{u}|^2 
    \qquad \text{and} \qquad 
    E_{\rm mag}=\frac{1}{2}|\mathbf{B}|^2.
\end{equation}

\noindent The Alfvénic Mach number is defined as $M_A=u_{\rm rms}/v_A$, where $u_{\rm rms}$ is the r.m.s velocity and $v_A=|\mathbf{B}|/\sqrt{\rho}$ is the Alfvén speed. The sonic Mach number is defined as $M_s=u_{\rm rms}/c_s$, where $c_s=\sqrt{\gamma p/\rho}$ is the sound speed. The eddy turnover time is defined in terms of the characteristic turbulent driving length scale as $t_{\rm eddy}=L/u_{\rm rms}$.

The magnetic energy evolves through three distinct stages: an initial phase of exponential growth, followed by approximately linear growth, and finally a statistically steady state. We define the statistically steady regime as the interval spanning $20 \leq t/t_{\rm eddy} \leq 50$, corresponding to the period after $E_{\rm mag}$ reaches saturation. During this interval, the \textsc{Spartha} simulations generally sustain higher magnetic energy levels than the \textsc{AthenaPK} simulations, although the differences are relatively modest, particularly between the fifth-order \textsc{AthenaPK} and \textsc{Spartha} results. These differences are also reflected in the Alfvénic Mach number $M_A$, with the \textsc{AthenaPK} simulations exhibiting higher values, consistent with their lower magnetic energy levels. In contrast, the kinetic energy remains approximately consistent across all simulations. The sonic Mach number remains close to $M_s \approx 0.2$, indicating that the overall compressibility of the flow is largely unaffected by the choice of numerical formulation and reconstruction order.


\begin{figure}
    \centering
    \includegraphics[width=\textwidth]{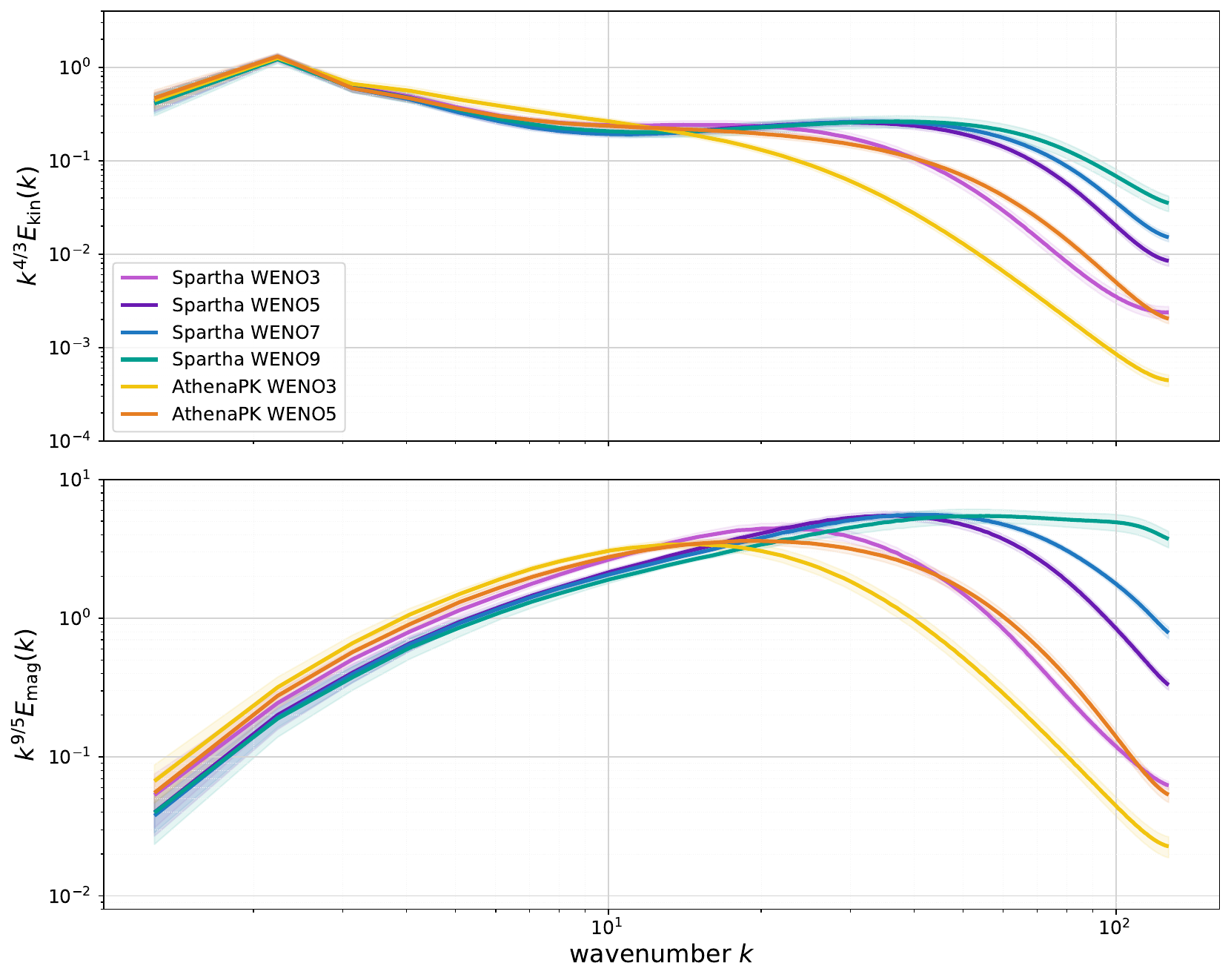}
    \caption{Compensated mean kinetic (top) and magnetic (bottom) energy spectra in the stationary regime for subsonic turbulence. The kinetic energy spectrum is compensated by $k^{-4/3}$, while the magnetic energy spectrum is compensated by $k^{-9/5}$. The semi-transparent regions surrounding each line indicate the standard deviation across outputs in the stationary regime. Both \textsc{AthenaPK} and \textsc{Spartha} exhibit an extension of the inertial range with increasing reconstruction order. The higher-order \textsc{Spartha} reconstructions also exhibit a shift in the spectral turnover toward higher wavenumbers, indicating that the spectra extend to smaller physical scales.}
    \label{fig:Turb-Ms-0.2-Power}
\end{figure}

Having established the statistically stationary regime, we now examine how kinetic and magnetic energy are distributed across spatial scales. By focusing on the turbulence after it has reached saturation, we can characterize its spectral properties without the influence of the initial magnetic-field amplification. Figure \ref{fig:Turb-Ms-0.2-Power} shows the compensated kinetic (top) and magnetic (bottom) power spectra as functions of wavenumber $k$, where the kinetic and magnetic spectra are compensated by $k^{-4/3}$ and $k^{-9/5}$, respectively. The spectra are averaged over the statistically stationary phase, $t / t_{\rm eddy} \geq 20$, with the shaded regions around each line indicating one standard deviation above and below the mean spectrum at each wavenumber. For \textsc{AthenaPK}, increasing the reconstruction order extends the range of wavenumbers over which the spectra maintain a consistent power-law behavior. The spectra from \textsc{Spartha} exhibit a similar extension of the inertial range toward higher wavenumbers with increasing reconstruction order, shifting the spectral turnover to progressively smaller physical scales.


\begin{figure}
    \centering
    \includegraphics[width=\textwidth]{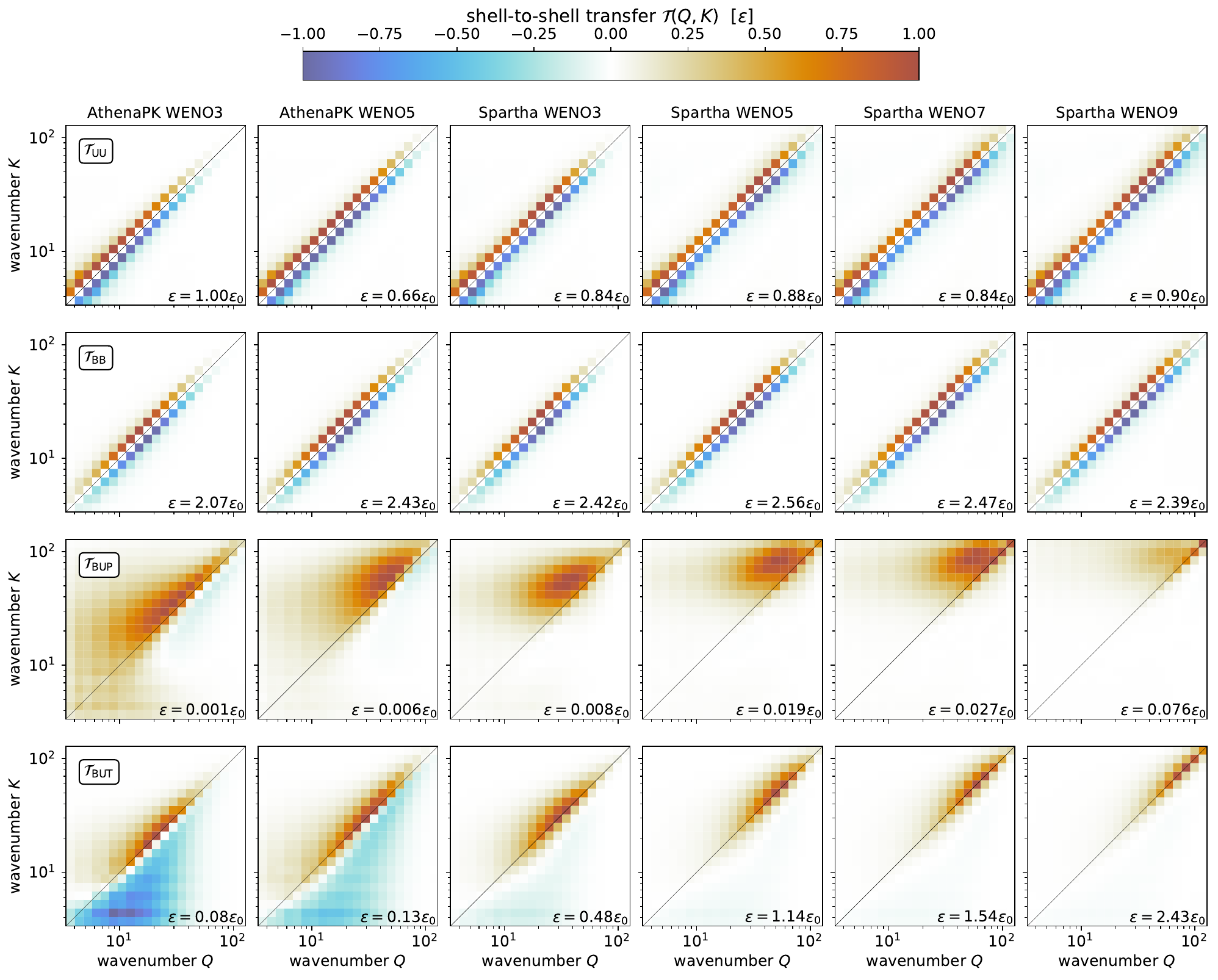}
    \caption{Mean energy transfer between shells $Q$ and $K$ for subsonic turbulence, showing the individual transfer terms (from top to bottom): $\mathcal{T}_{\rm UU}$, $\mathcal{T}_{\rm BB}$, $\mathcal{T}_{\rm BUP}$, and $\mathcal{T}_{\rm BUT}$. Each panel uses a symmetric color scale spanning $-\epsilon$ to $\epsilon$, where $\epsilon$ is the maximum value of $\mathcal{T}_{\rm UU}$ obtained using third-order reconstruction in \textsc{AthenaPK}. The corresponding value of $\epsilon$ is indicated in the bottom-right corner of each panel. \textsc{Spartha} exhibits local kinetic ($\mathcal{T}_{\rm UU}$) and magnetic ($\mathcal{T}_{\rm BB}$) energy cascades at higher wavenumbers compared to \textsc{AthenaPK}. Higher-order \textsc{Spartha} schemes also promote enhanced magnetic-to-kinetic energy transfer via magnetic pressure ($\mathcal{T}_{\rm BUP}$) and tension ($\mathcal{T}_{\rm BUT}$) at smaller scales.}
    \label{fig:Turb-Ms-0.2-Cross-Trans}
\end{figure}

While the power spectra characterize the distribution of energy across spatial scales, they do not directly describe the mechanisms responsible for energy transfer between those scales. To further investigate these interactions, we examine shell-to-shell energy transfers, which quantify the exchange of energy between different wavenumber ranges. Figure \ref{fig:Turb-Ms-0.2-Cross-Trans} shows the individual transfers associated with $\mathcal{T}_{\rm UU}$, $\mathcal{T}_{\rm BB}$, $\mathcal{T}_{\rm BUP}$, and $\mathcal{T}_{\rm BUT}$, computed using logarithmic binning. Each transfer represents the energy transferred from a source shell $Q$ to a destination shell $K$. Each panel uses its own symmetric color scale, ranging from $-\epsilon$ to $\epsilon$, with the scales normalized relative to the maximum $\mathcal{T}_{UU}$ value obtained with third-order \textsc{WENO} reconstruction in \textsc{AthenaPK}. The corresponding normalization value of $\epsilon$ is indicated in the bottom-right corner of each panel. Across all simulations, the kinetic-to-kinetic and magnetic-to-magnetic transfers, shown in the top two rows, are strongly localized near the diagonal, indicating predominantly local interactions between wavenumber shells. In all cases, energy is transferred from each shell to the next smaller-scale shell, while energy is received from the next larger-scale shell. As the reconstruction order increases, the transfer patterns extend to higher wavenumbers, indicating that the schemes capture more energy exchange at smaller spatial scales. 

The magnetic-to-kinetic energy transfer mediated by magnetic pressure, $\mathcal{T}_{\rm BUP}$, is substantially weaker than the other transfer terms. Nevertheless, it exhibits a positive, non-local transfer across a broad range of wavenumbers, rather than being concentrated near the diagonal. For \textsc{Spartha}, this transfer becomes more pronounced at higher wavenumbers as the reconstruction order increases, indicating stronger transfer of magnetic energy to kinetic energy at smaller spatial scales. The corresponding kinetic-to-magnetic transfer, $\mathcal{T}_{\rm UBP}$, is omitted because its transfer pattern is related to that of $\mathcal{T}_{\rm BUP}$ by transposition and a change in sign. 

The magnetic-to-kinetic energy transfer mediated by magnetic tension, $\mathcal{T}_{\rm BUT}$, exhibits a much stronger dependence on the numerical algorithm used. While the transfer remains relatively weak and broadly distributed across spectral space for \textsc{AthenaPK}, the higher-order \textsc{Spartha} simulations exhibit increasingly strong transfer localized at high wavenumbers. This trend indicates enhanced transfer of magnetic energy to kinetic energy at smaller spatial scales as the reconstruction order increases in \textsc{Spartha}. The corresponding kinetic-to-magnetic transfer, $\mathcal{T}_{\rm UBT}$, is omitted because its transfer pattern is related to that of $\mathcal{T}_{\rm BUT}$ by transposition and a change in sign.


\begin{figure}
    \centering
    \includegraphics[width=\textwidth]{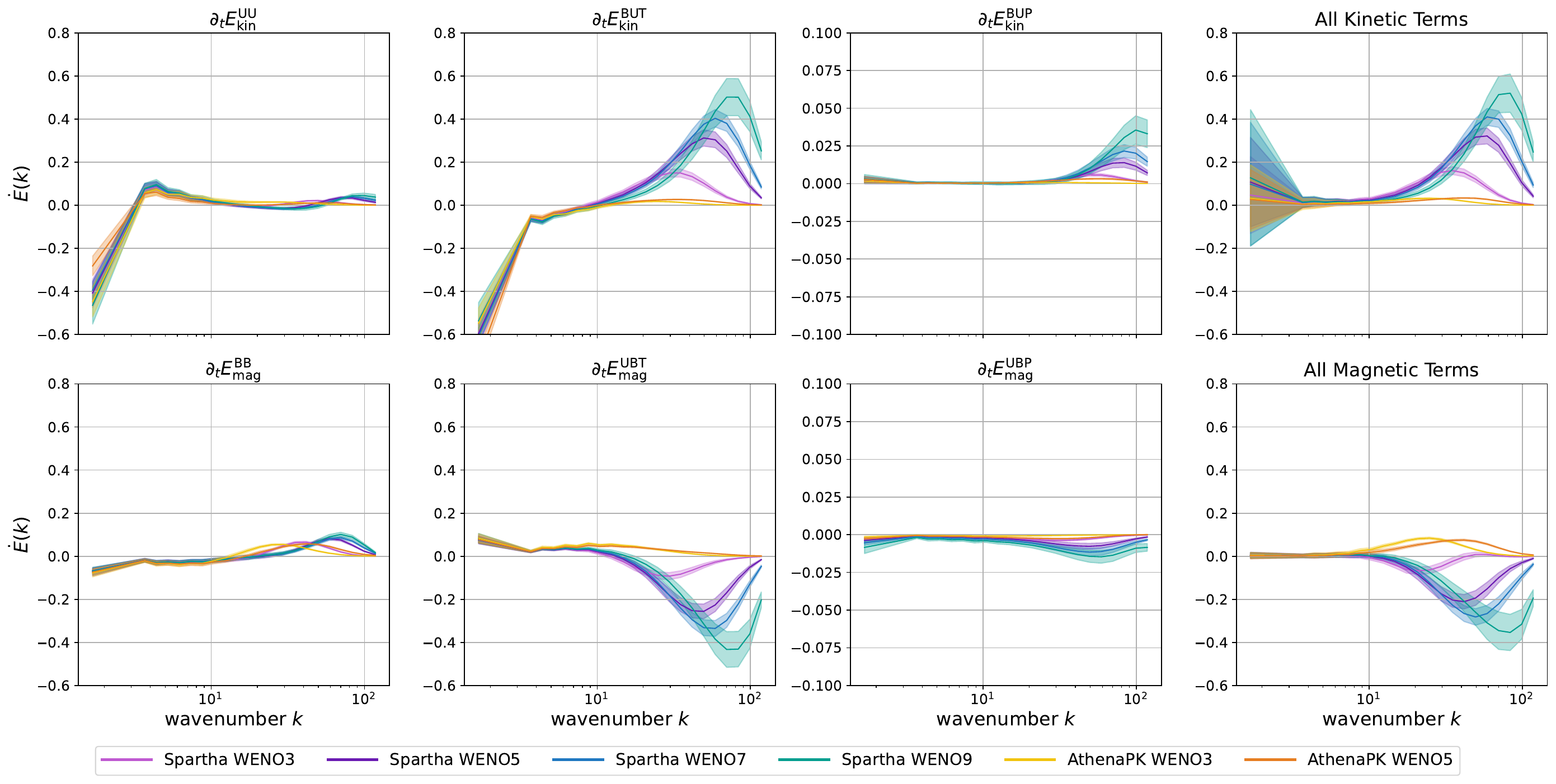}
    \caption{Mean scale-wise rate of change in the kinetic (top) and magnetic (bottom) energy budgets for subsonic turbulence. Energy is transferred into (positive) or out of (negative) a shell from (or to) all other shells. The dominant energy transfer is from magnetic to kinetic energy, mediated by magnetic tension. The transfers mediated by magnetic pressure (in the third column) are plotted using a smaller vertical-axis range to account for their lower magnitudes relative to the other transfers.}
    \label{fig:Turb-Ms-0.2-Eng-Trans}
\end{figure}

To further quantify the net effect of these transfers at each scale, we follow the approach of Grete et al. \cite{grete_as_2023} and examine the scale-wise rate of change in kinetic and magnetic energy. In driven turbulence energy is injected at large spatial scales, where it generates eddies that transfer energy to progressively smaller scales through the turbulent cascade. Across the inertial range, energy is transferred at an approximately constant rate before reaching the smallest scales, where it is dissipated through viscous and resistive effects. In DNS, the physical dissipation scales are explicitly resolved, whereas in ILES, dissipation is provided by the numerical scheme. In a statistically stationary state the net rate of change in energy is therefore expected to be concentrated near the energy-injection and dissipation scales, with the net change remaining comparatively small throughout the inertial range. The scale-wise rate of change in energy associated with a transfer term $\mathcal{T}_{\rm XY}(Q,K)$ is obtained by summing over all source wavenumber shells $Q$:

\begin{equation}
    \dot{E}_{\rm XY} (K) = \sum_Q \mathcal{T}_{\rm XY}(Q, K)
\end{equation}

Figure \ref{fig:Turb-Ms-0.2-Eng-Trans} shows the scale-wise rates of change in the kinetic (top row) and magnetic (bottom row) energy budgets. From left to right, the columns show the kinetic-to-kinetic transfer and magnetic-to-magnetic transfer, the transfers mediated by magnetic tension, the transfers mediated by magnetic pressure, and the total rate of change in kinetic and magnetic energy, given by Eqs. \eqref{eqn:partial_tE_kin^K} and \eqref{eqn:partial_tE_mag^K}, respectively. Consistent with the shell-to-shell transfer results, the scale-wise budgets reveal a substantial net transfer of energy from magnetic energy to kinetic energy, mediated by magnetic tension.


\begin{figure}
    \centering
    \includegraphics[width=\textwidth]{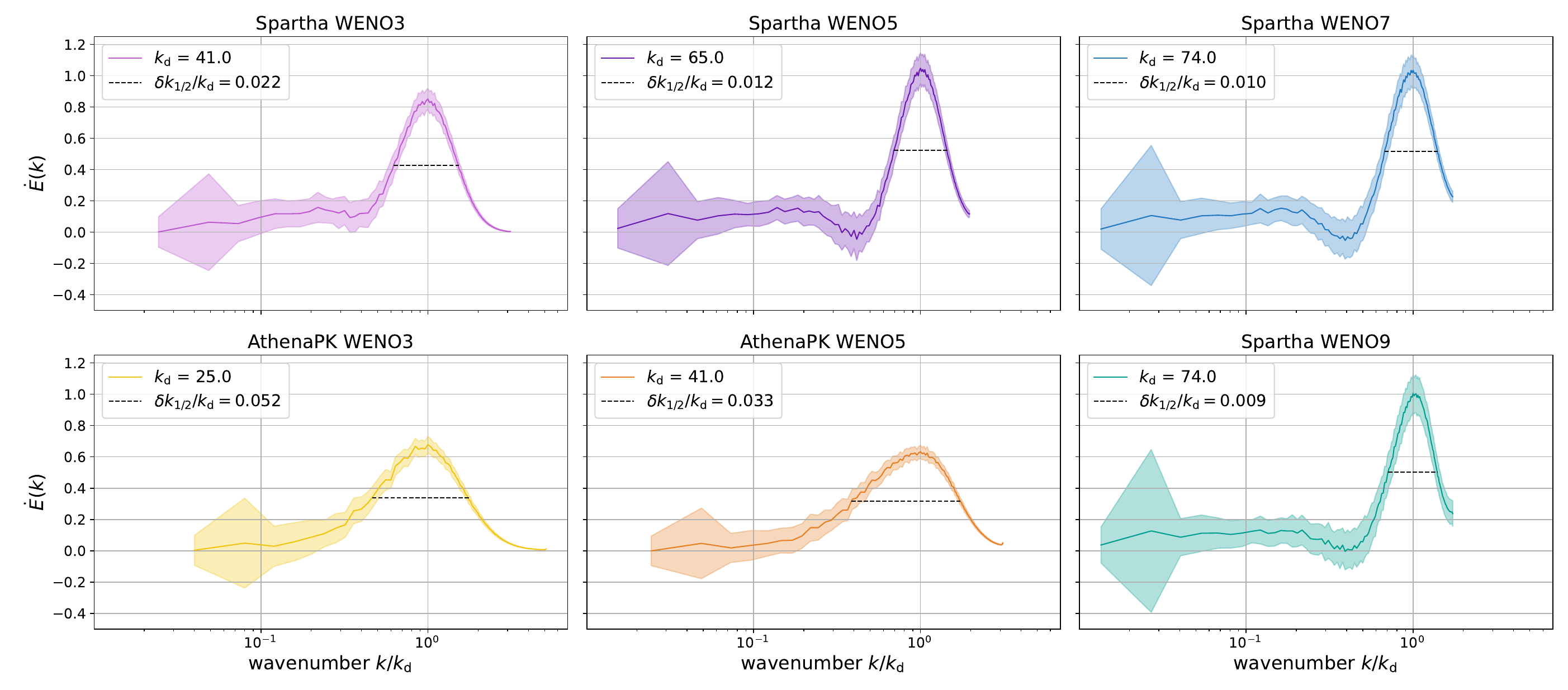}
    \caption{Mean total rate of change of energy ($\partial_t E_{kin}^K + \partial_t E_{mag}^K$) for subsonic turbulence, plotted using linear wavenumber bins. The horizontal axis is normalized by the dissipation wavenumber $k_d$, defined as the wavenumber at which the total rate of change reaches its maximum. The horizontal dashed lines indicate the FWHM of each spectral peak, with the corresponding normalized widths given by $\delta k_{1/2}/k_d$. As the reconstruction order increases, the dissipation wavenumber shifts to higher wavenumbers while the normalized FWHM decreases, indicating increasingly localized spectral peaks.}
    \label{fig:Turb-Ms-0.2-Num-Diss-Peaks}
\end{figure}

To further characterize the scales at which the numerical schemes dissipate energy, we combine the kinetic and magnetic energy budgets by summing Eqs. \eqref{eqn:partial_tE_kin^K} and \eqref{eqn:partial_tE_mag^K}. Figure \ref{fig:Turb-Ms-0.2-Num-Diss-Peaks} shows the temporal mean of the resulting total rate of change in energy, $\partial_t E_{\rm kin}^K+\partial_t E_{\rm mag}^K$, for all six simulations. We define the dissipation wavenumber, $k_d$, as the wavenumber at which this quantity reaches its maximum and use linear binning to to better resolve the peak structure. The wavenumber corresponding to peak dissipation increases with reconstruction order, indicating that higher-order methods shift the peak of the net energy change toward smaller spatial scales.

In addition to this shift, the spectral peaks become increasingly pronounced and narrow with increasing reconstruction order, indicating a more concentrated distribution of the net energy change across wavenumbers. To quantify this narrowing, we calculate the full width at half maximum (FWHM) of each peak, with the half-maximum crossing wavenumbers determined through linear interpolation. The resulting width, $\delta k_{1/2}$, is normalized by the corresponding wavenumber of peak dissipation, $k_d$, and the FWHM of each spectral peak is indicated by horizontal dashed lines. The normalized widths decrease monotonically across the six simulations, demonstrating that the spectral peaks become increasingly localized in wavenumber relative to the dissipation scale.

Having characterized the location and width of the spectral peaks, we now compare the overall distribution of the net energy change across scales by plotting the spectra against the normalized wavenumber, $k/k_d$. This normalization allows us to compare the spectral distributions relative to the characteristic dissipation scale of each simulation. \textsc{AthenaPK} exhibits a broader, more diffuse profile, with substantial activity beyond $k/k_d=1$, suggesting that energy transfer extends into wavenumber ranges where the numerical solution may be increasingly affected by numerical dissipation. In contrast, the \textsc{Spartha} profiles are more narrowly concentrated in wavenumber space, with the spectral distributions remaining largely confined to $k/k_d \lesssim 1$, particularly at higher reconstruction orders. Having characterized the influence of numerical formulation and reconstruction order on subsonic turbulence, we now turn to the nearly incompressible regime to examine whether these trends persist under different flow conditions.

\subsection{Nearly Incompressible Regime}\label{subsection:NearlyIncompressible}


\begin{figure}
    \centering
    \includegraphics[width=\textwidth]{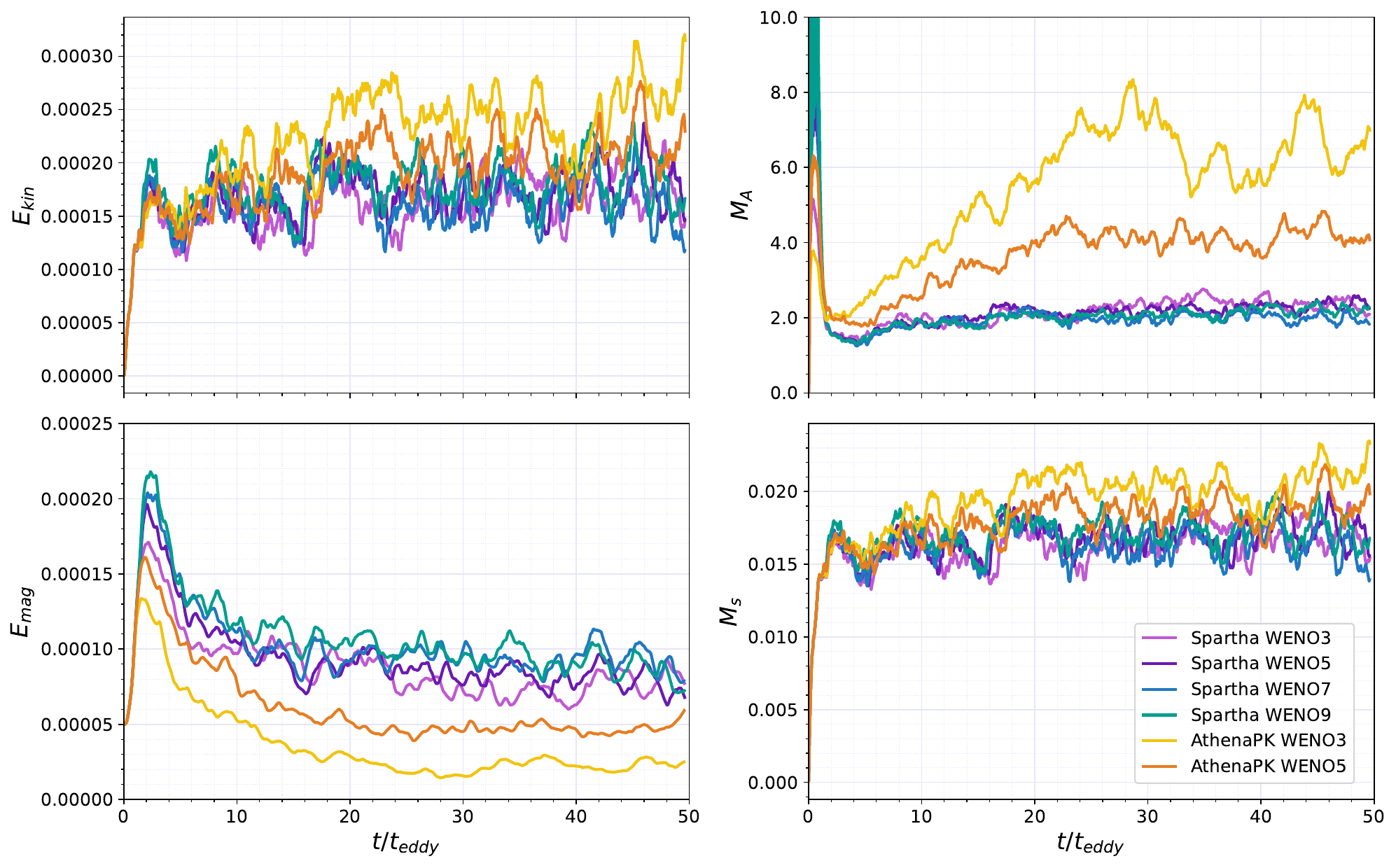}
    \caption{Temporal evolution of the total kinetic energy ($E_{\rm kin}$, top left), total magnetic energy ($E_{\rm mag}$, bottom left), mean Alfvénic Mach number ($M_A$, top right), and mean sonic Mach number ($M_s$, bottom right) for all \textsc{Spartha} and \textsc{AthenaPK} simulations. Unlike the subsonic regime, the magnetic energy initially increases, then declines from its peak before approaching saturation. The stationary regime is defined over the same interval, $20 \leq t/t_{\mathrm{eddy}} \leq 50$.}
    \label{fig:Turb-Ms-0.02-Hst}
\end{figure}

We now extend our analysis to nearly incompressible turbulence, $M_s \approx 0.02$, to examine how differences in numerical formulation and reconstruction order influence the evolution of kinetic and magnetic energy in a reduced-compressibility regime. Figure \ref{fig:Turb-Ms-0.02-Hst} shows the temporal evolution of the total kinetic energy ($E_{\rm kin}$, top left), total magnetic energy ($E_{\rm mag}$, bottom left), mean Alfvénic Mach number ($M_A$, top right), and mean sonic Mach number ($M_s$, bottom right) as functions of eddy turnover time. In contrast to the subsonic regime, the magnetic energy initially grows before declining from its peak toward a statistically steady level. For \textsc{AthenaPK}, the magnetic energy decreases to approximately its initial value in the fifth-order reconstruction and falls below it in the third-order reconstruction. We define the statistically steady regime as the interval spanning $20 \leq t/t_{\rm eddy} \leq 50$, after the magnetic energy reaches saturation.

The differences between \textsc{AthenaPK} and \textsc{Spartha} are more pronounced in this nearly incompressible regime, particularly in the magnetic energy and the Alfvénic Mach number. The \textsc{Spartha} simulations sustain higher magnetic energy levels and correspondingly lower Alfvénic Mach numbers than the \textsc{AthenaPK} simulations. These differences may be related to the greater numerical dissipation associated with conventional Godunov-type methods in the low-Mach-number regime \citep{thornber_improved_2008,fleischmann_shock-stable_2020,minoshima_low-dissipation_2021,watt_mitigating_2025}. In contrast, the kinetic energy and sonic Mach number remain relatively similar across the simulations, with \textsc{AthenaPK} exhibiting slightly higher values. 

\begin{figure}
    \centering
    \includegraphics[width=\textwidth]{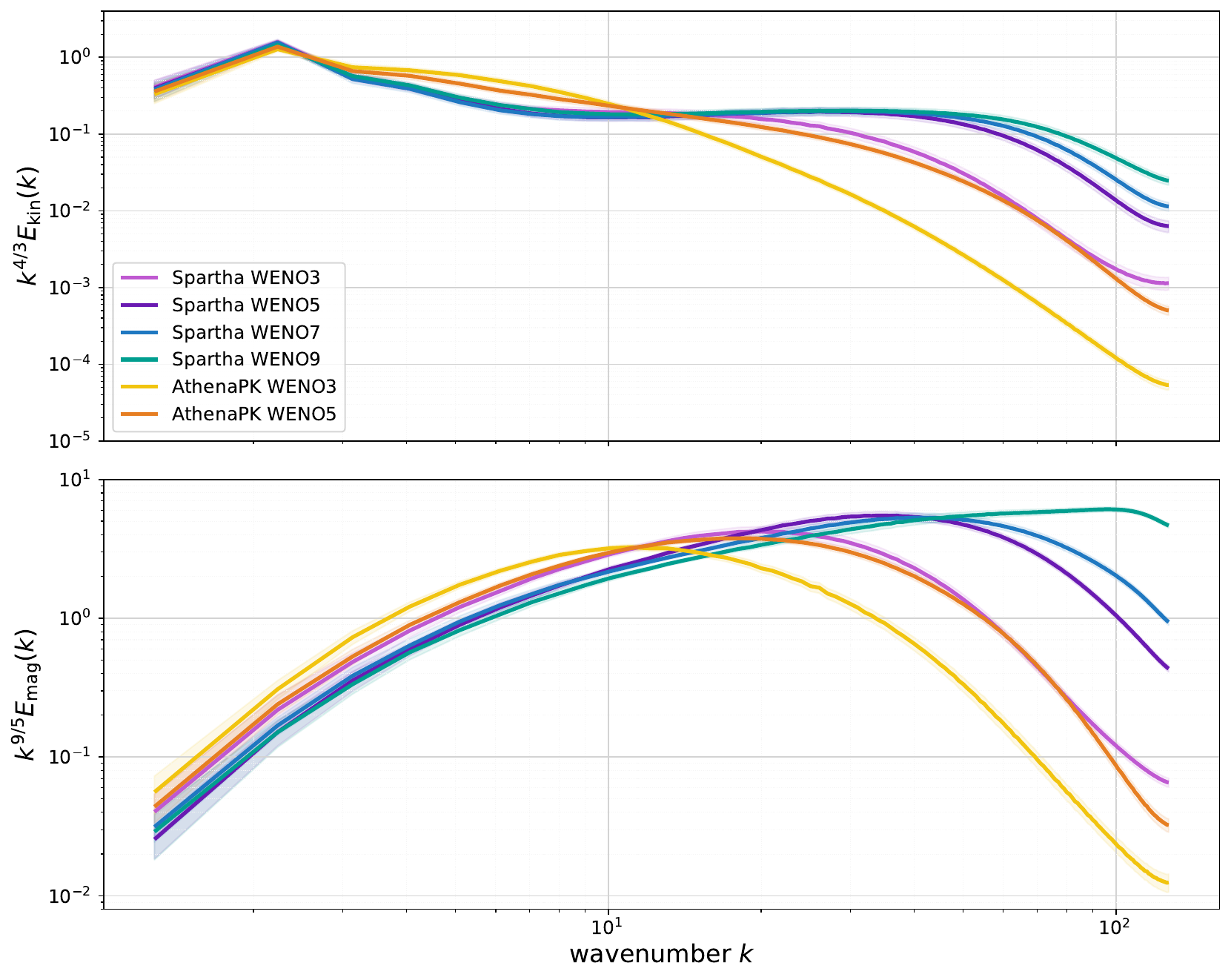}
    \caption{Compensated mean kinetic (top) and magnetic (bottom) energy spectra in the stationary regime for nearly incompressible turbulence. The kinetic energy spectrum is compensated by $k^{-4/3}$, while the magnetic energy spectrum is compensated by $k^{-9/5}$. The semi-transparent regions surrounding each line indicate the standard deviation across outputs in the stationary regime. As in the subsonic case, both \textsc{AthenaPK} and \textsc{Spartha} exhibit an extension of the inertial range toward higher wavenumbers with increasing reconstruction order. In \textsc{Spartha}, the spectral turnover also shifts toward higher wavenumbers with increasing reconstruction order, indicating an extension of the spectra to smaller physical scales.}
    \label{fig:Turb-Ms-0.02-Power}
\end{figure}

We next examine the kinetic and magnetic power spectra for the nearly incompressible regime. Figure \ref{fig:Turb-Ms-0.02-Power} shows the compensated kinetic (top) and magnetic (bottom) power spectra as functions of wavenumber $k$, averaged over the statistically stationary phase. The shaded regions around each line indicate the standard deviation, and the kinetic and magnetic spectra are compensated by $k^{-4/3}$ and $k^{-9/5}$, respectively. The spectra exhibit trends similar to those observed for the subsonic regime. In both \textsc{AthenaPK} and \textsc{Spartha}, higher reconstruction orders extend the inertial range toward higher wavenumbers, with the spectral turnover in \textsc{Spartha} shifting toward progressively smaller physical scales. Notably, in both Mach number regimes, \textsc{Spartha} with a third-order WENO reconstruction produces spectra similar to those obtained with fifth-order WENO reconstruction in \textsc{AthenaPK}.

\begin{figure}
    \centering
    \includegraphics[width=\textwidth]{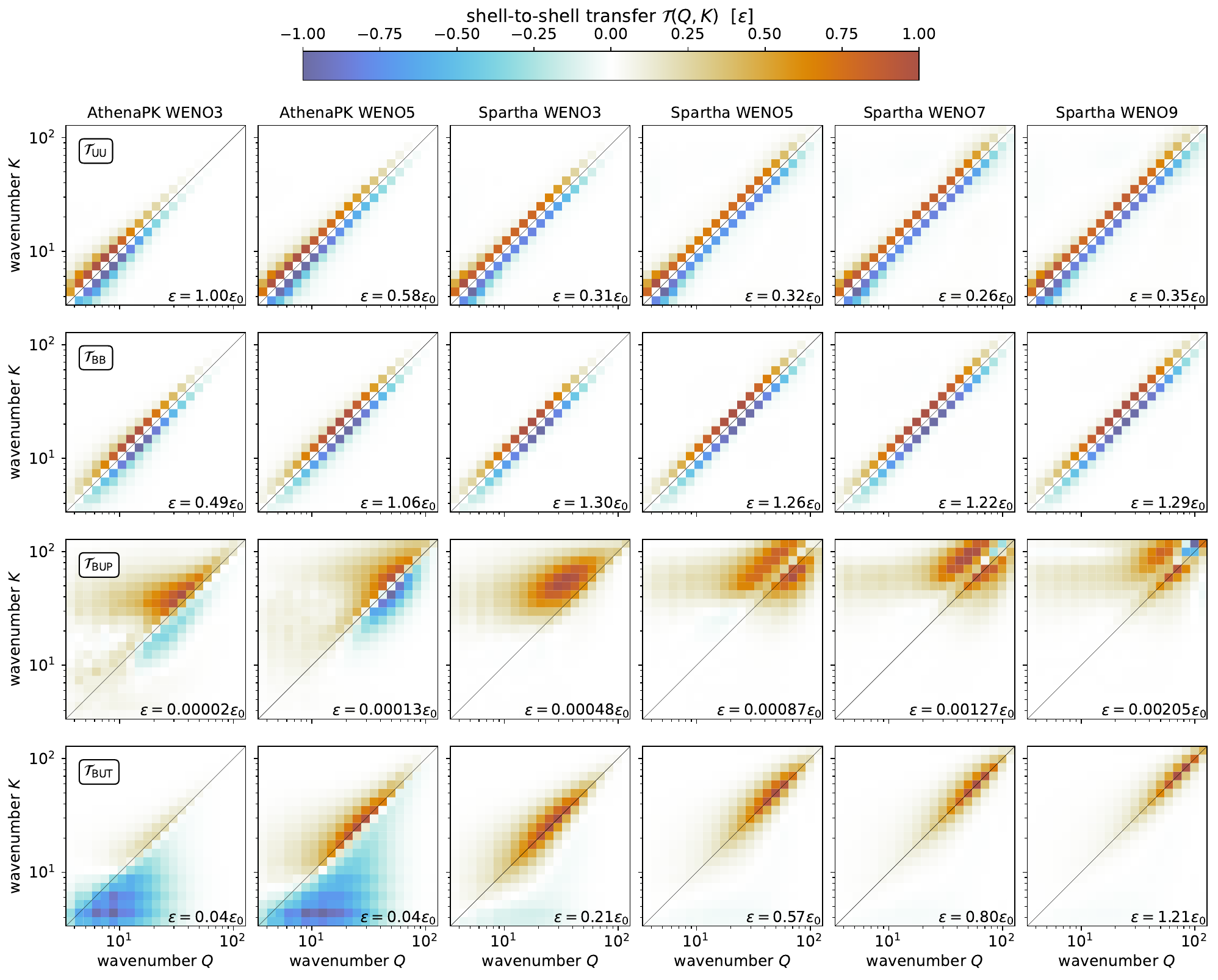}
    \caption{Mean energy transfer between shells $Q$ and $K$ for nearly incompressible turbulence, showing the individual transfer terms (from top to bottom): $\mathcal{T}_{\rm UU}$, $\mathcal{T}_{\rm BB}$, $\mathcal{T}_{\rm BUP}$, and $\mathcal{T}_{\rm BUT}$. Each panel uses a symmetric color scale spanning $-\epsilon$ to $\epsilon$, where $\epsilon$ is the maximum value of $\mathcal{T}_{\rm UU}$ obtained using third-order reconstruction in \textsc{AthenaPK}. The corresponding value of $\epsilon$ is indicated in the bottom-right corner of each panel. As in the subsonic regime, \textsc{Spartha} exhibits local kinetic ($\mathcal{T}_{\rm UU}$) and magnetic ($\mathcal{T}_{\rm BB}$) energy cascades extending to higher wavenumbers. Higher-order schemes also enhance magnetic-to-kinetic energy transfer via magnetic pressure ($\mathcal{T}_{\rm BUP}$) and tension ($\mathcal{T}_{\rm BUT}$) at smaller scales.}
    \label{fig:Turb-Ms-0.02-Cross-Trans}
\end{figure}

\begin{figure}
    \centering
    \includegraphics[width=\textwidth]{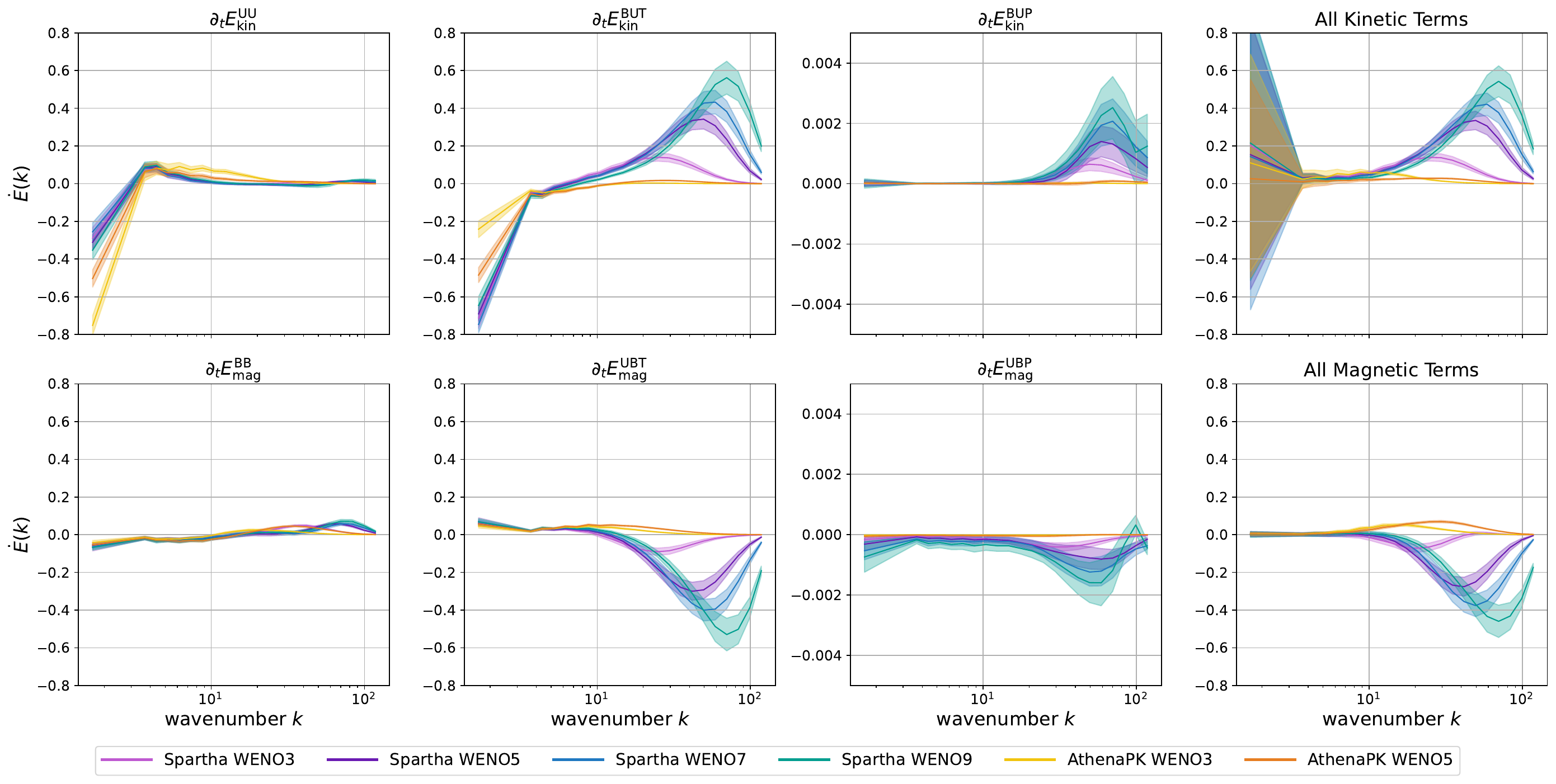}
    \caption{Mean scale-wise rate of change in the kinetic (top) and magnetic (bottom) energy budgets for nearly incompressible turbulence. Energy is transferred into (positive) or out of (negative) a shell from (or to) all other shells. As in the subsonic regime, the dominant energy transfer is from magnetic to kinetic energy, mediated by magnetic tension. Magnetic-pressure-mediated transfers (third column) are plotted using a smaller vertical-axis range to account for their lower magnitudes relative to the other transfers.}
    \label{fig:Turb-Ms-0.02-Eng-Trans}
\end{figure}

The corresponding shell-to-shell energy transfers, shown in Fig. \ref{fig:Turb-Ms-0.02-Cross-Trans}, are computed using logarithmic binning and separated into contributions from $\mathcal{T}_{\rm UU}$, $\mathcal{T}_{\rm BB}$, $\mathcal{T}_{\rm BUP}$, and $\mathcal{T}_{\rm BUT}$. The cross-scale transfer patterns exhibit trends similar to those observed for the subsonic regime. The kinetic-to-kinetic and magnetic-to-magnetic transfers remain strongly localized near the diagonal, indicating predominantly local interactions between wavenumber shells, with transfer patterns extending to higher wavenumbers as the reconstruction order increases. The magnetic-to-kinetic transfer mediated by magnetic pressure, $\mathcal{T}_{\rm BUP}$, remains comparatively weak and broadly distributed across wavenumber space, while the transfer mediated by magnetic tension, $\mathcal{T}_{\rm BUT}$, exhibits a stronger dependence on the numerical scheme. In particular, higher-order \textsc{Spartha} simulations show increasingly strong transfer at high wavenumbers, indicating enhanced transfer of magnetic energy to kinetic energy at smaller spatial scales. As in the analysis of the subsonic regime, the corresponding reverse transfer terms, $\mathcal{T}_{\rm UBP}$ and $\mathcal{T}_{\rm UBT}$, are omitted. The resulting scale-wise rates of change in kinetic and magnetic energy are presented in Fig. \ref{fig:Turb-Ms-0.02-Eng-Trans}, with kinetic energy shown in the top row and magnetic energy in the bottom row. These distributions exhibit trends similar to those observed in the subsonic regime, with the dominant net energy transfer occurring from magnetic to kinetic energy through magnetic tension.


\begin{figure}
    \centering
    \includegraphics[width=\textwidth]{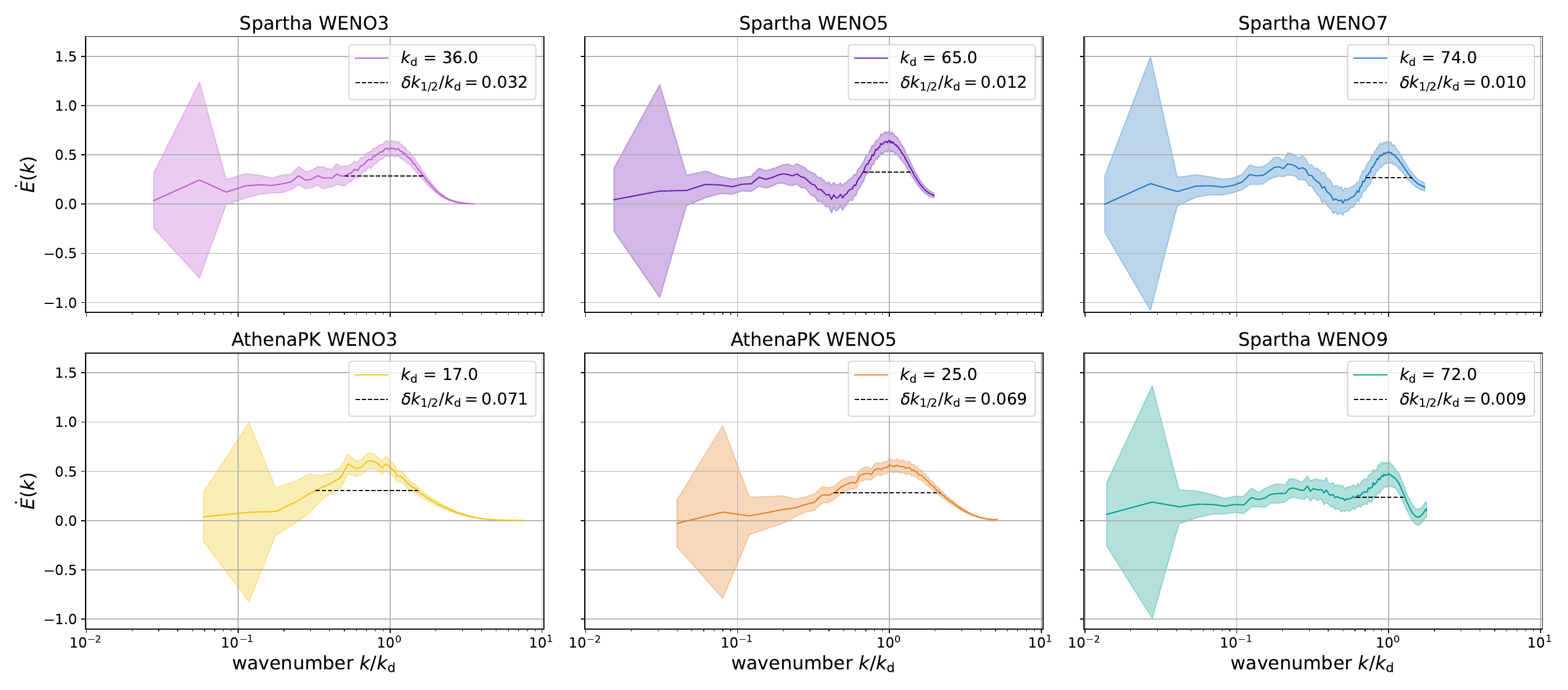}
    \caption{Mean total rate of change of energy ($\partial_t E_{\rm kin}^K + \partial_t E_{\rm mag}^K$) for nearly incompressible turbulence, plotted using linear wavenumber bins. The horizontal axis is normalized by the dissipation wavenumber $k_d$, defined as the wavenumber at which the total rate of change reaches its maximum. The horizontal dashed lines indicate the FWHM of each spectral peak, with the corresponding normalized widths given by $\delta k_{1/2}/k_d$. As in the subsonic regime, the dissipation wavenumber shifts to higher wavenumbers with increasing reconstruction order, while the normalized FWHM decreases, indicating increasingly localized spectral peaks.}
    \label{fig:Turb-Ms-0.02-Num-Diss-Peaks}
\end{figure}

As a final comparison, we consider the total rates of change of kinetic and magnetic energy in the nearly incompressible regime. Figure \ref{fig:Turb-Ms-0.02-Num-Diss-Peaks} shows the temporal mean of $\partial_t E_{\rm kin}^K+\partial_t E_{\rm mag}^K$, computed using linear wavenumber bins to better resolve the peak structure. As in the subsonic regime, the peak-defined dissipation wavenumber, $k_d$, shifts toward higher wavenumbers with increasing reconstruction order. The FWHM of the spectral peaks also decreases with increasing reconstruction order, indicating that the net energy change becomes more narrowly concentrated around the dissipation wavenumber. When plotted against the normalized wavenumber $k/k_d$, \textsc{AthenaPK} exhibits a broader energy-transfer profile, with substantial activity beyond $k/k_d=1$, suggesting that energy transfer extends to scales where the numerical solution may be poorly resolved. In contrast, the \textsc{Spartha} profiles are more narrowly concentrated in wavenumber space, with the spectral distributions remaining largely confined to $k/k_d \lesssim 1$, particularly at higher reconstruction orders. Compared to the subsonic regime, the nearly incompressible turbulence exhibits a more substantial contribution from numerical dissipation across a wider range of wavenumbers, as indicated by the persistence of significant residual energy flux over a broader spectral range.

\section{Discussion} \label{section:Discussion}


The results presented in this work demonstrate that the choice of numerical formulation and reconstruction order can significantly influence the representation of forced, nearly isothermal MHD turbulence. Across the two Mach-number regimes considered, the energy spectra, shell-to-shell transfer functions, and scale-wise energy budgets reveal differences in both the range of spatial scales captured by the simulations and the distribution of energy transfer across those scales. The kinetic and magnetic energy spectra show that increasing the reconstruction order shifts the spectral turnover toward higher wavenumbers, extending the range of dynamically active scales toward smaller spatial scales. The shell-to-shell transfer functions provide further insight into these spectral features. The kinetic-to-kinetic and magnetic-to-magnetic transfers are predominantly localized near the diagonal in wavenumber space, indicating that energy transfer within each field is largely local in scale. As the reconstruction order increases, these transfer patterns extend toward higher wavenumbers, consistent with the broader range of active scales observed in the energy spectra.

While the transfers within each field are largely localized in wavenumber space, the transfers between kinetic and magnetic energy reservoirs exhibit distinct behavior depending on the transfer mechanism and numerical configuration. Magnetic tension provides the dominant net transfer from magnetic to kinetic energy, whereas magnetic-pressure-mediated transfer is comparatively weak. The scale-wise energy budgets reinforce this interpretation by showing how the individual transfer mechanisms combine to determine the net change in kinetic and magnetic energy across wavenumbers. Together, these results demonstrate that the numerical configurations differ not only in the range of scales over which energy transfer occurs, but also in the distribution of transfer across wavenumber space.

The scale-wise rates of change in total energy also reveal differences in both the location and distribution of numerical dissipation across wavenumbers. Increasing the reconstruction order in \textsc{Spartha} shifts the peak-defined dissipation wavenumber $k_d$ toward higher wavenumbers, indicating that numerical dissipation becomes more pronounced at progressively smaller spatial scales. In contrast, the \textsc{AthenaPK} configurations exhibit peaks at lower wavenumbers and broader distributions, indicating that their energy-transfer profiles extend over a wider range of scales. These differences in profile width are also reflected in the measured FWHM, with larger values for the \textsc{AthenaPK} configurations. When the profiles are normalized by $k_d$, the \textsc{AthenaPK} configurations exhibit appreciable activity beyond the peak location. Because the peak-defined dissipation scale is an operational measure rather than a strict cutoff, activity beyond the peak does not necessarily indicate that the corresponding scales are unresolved. Nevertheless, these differences show that a single dissipation wavenumber is insufficient to characterize the numerical configurations, as the distribution of energy transfer across wavenumbers also depends on the numerical method.


In statistically stationary turbulence, the time-averaged total energy budget is balanced, such that the net rates of change in kinetic and magnetic energy vanish when summed over all scales. In ILES turbulence simulations, explicit viscous and resistive terms are absent, and their dissipative effects are instead represented by the numerical dissipation inherent to the discretization. Understanding how this dissipation removes energy across different spatial scales is therefore essential for characterizing its role in balancing the turbulent energy budget and shaping the energy cascade (see, e.g., \cite{grete_as_2023, kriel_fundamental_2023, shivakumar_numerical_2025, hua_characterization_2026, kumar_as_2026}).

To investigate the spectral characteristics of numerical dissipation, we follow the approach of Grete et al. \cite{grete_as_2023}, who examined the energy transfer rates in ILES by comparing them with the behavior predicted by standard viscosity and resistivity. We extend their analysis to include higher-order dissipative operators, allowing us to investigate how the spectral distribution of numerical dissipation changes with increasing reconstruction order. Since explicit dissipative terms are absent in ILES, we characterize the residual numerical dissipation through the energy transfer terms in Eqs. \eqref{eqn:partial_tE_kin^K} and \eqref{eqn:partial_tE_mag^K}. Specifically, we define the residual numerical dissipation as: 

\begin{equation}
\mathcal{D}_\mathrm{kin} (K) =  - \int \sum_\mathrm{Q} (\mathcal{T}_{\mathrm{UU}} + \mathcal{T}_{\mathrm{BUT}} + \mathcal{T}_{\mathrm{BUP}} + \mathcal{T}_{\mathrm{PU}} + \mathcal{T}_{\mathrm{FU}}) \mathrm{d} \textbf{x} ,
\end{equation}

\begin{equation}
\mathcal{D}_\mathrm{mag} (K) = - \int \sum_\mathrm{Q} (\mathcal{T}_{\mathrm{BB}} + \mathcal{T}_{\mathrm{UBT}} + \mathcal{T}_{\mathrm{UBP}}) \mathrm{d} \textbf{x} ,
\end{equation}

\noindent for the kinetic and magnetic energy, respectively. Each transfer term in these summations is evaluated directly from the simulation data, allowing the residual numerical dissipation to be characterized without making assumptions about its underlying form. We then perform linear least-squares fits to compare the total rate of change in energy, $\partial_t E_{\rm kin}^K + \partial_t E_{\rm mag}^K$, with the spectral behavior predicted by standard viscosity and resistivity (i.e., a term exhibiting behavior equivalent to the expression of physical viscosity and resistivity), as well as hyperviscosity and hyperresistivity (i.e., terms with higher-order derivative structures).

\begin{figure}
    \centering
    \includegraphics[width=\textwidth]{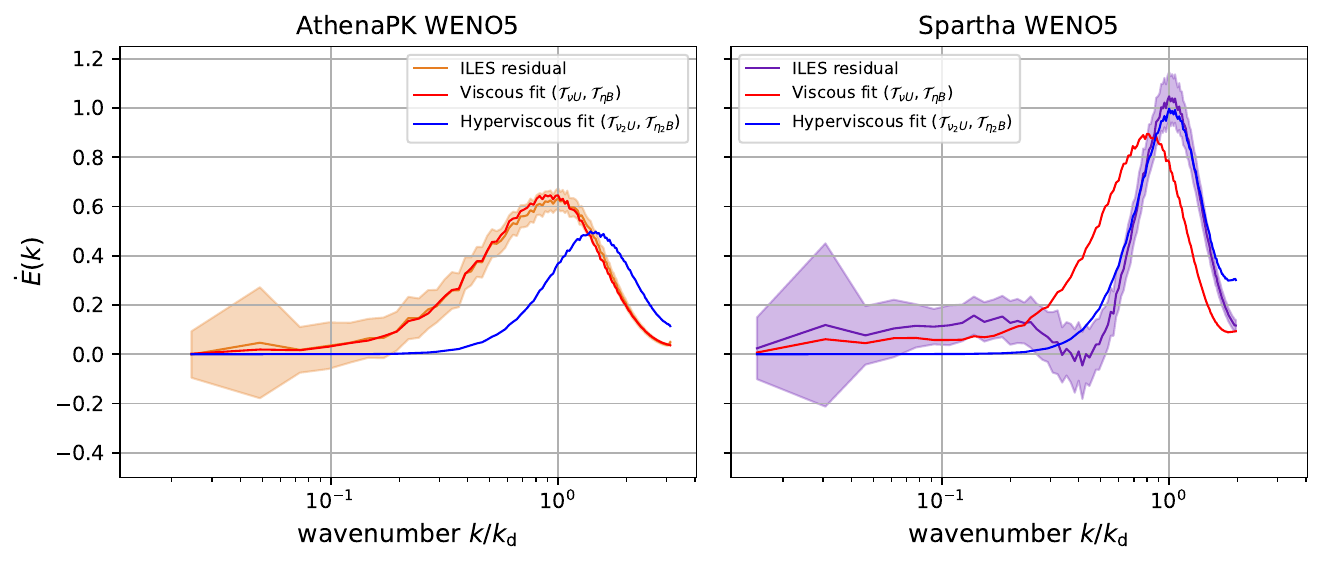}
    \caption{Temporal mean total rate of change in kinetic and magnetic energy, $\partial_t E_{kin}^K + \partial_t E_{mag}^K$, for subsonic turbulence using fifth-order \textsc{WENO} reconstruction. The ILES residual data shown are identical to those presented in Fig. \ref{fig:Turb-Ms-0.2-Num-Diss-Peaks}. Linear wavenumber bins are used, with the wavenumber normalized by the dissipation wavenumber, $k_d$. \textsc{AthenaPK} is shown on the left and \textsc{Spartha} on the right. The combined effective numerical dissipation is fitted using standard viscosity and resistivity (red) and hyperviscosity and hyperresistivity (blue).}
    \label{fig:Turb-Ms-0.2-Num-Diss-Fits}
\end{figure}

Figure \ref{fig:Turb-Ms-0.2-Num-Diss-Fits} compares the fitted dissipation profiles for the fifth-order \textsc{WENO} reconstruction methods implemented in \textsc{AthenaPK} and \textsc{Spartha} for the subsonic simulations. The ILES residual data shown are identical to those presented in Fig. \ref{fig:Turb-Ms-0.2-Num-Diss-Peaks}. The combined effective numerical dissipation for fifth-order \textsc{AthenaPK} is better described by standard viscosity and resistivity, whereas fifth-order \textsc{Spartha} is better captured by hyperviscosity and hyperresistivity. This difference reflects how the underlying discretizations influence the scale dependence of numerical dissipation, with \textsc{AthenaPK} employing a formally second-order finite-volume discretization and \textsc{Spartha} a formally fifth-order finite-difference discretization.

It is important to emphasize that these fits are not intended to identify the physical mechanisms responsible for numerical dissipation, nor do they imply that the numerical schemes behave as though explicit viscous, resistive, or higher-order dissipative terms were present. Rather, these operators serve as phenomenological models for characterizing the spectral dependence of the numerical dissipation. This interpretation can be considered in the context of the method of modified equations, in which discretization errors are represented by additional derivative terms in the governing equations that can introduce scale-dependent dissipative effects \cite{margolin_design_2005, aspden_analysis_2008, thornber_improved_2008, grinstein_numerical_2023}. The higher-order spatial discretization employed by \textsc{Spartha} may therefore contribute to numerical dissipation with a spectral dependence more closely resembling that of higher-order dissipative operators, while the \textsc{AthenaPK} results are more consistent with standard diffusion. At the highest reconstruction orders, however, the narrowing of the numerical dissipation spectrum suggests that alternative phenomenological models may be needed to adequately capture its spectral dependence. While the fifth-order results are consistent with the proposed viscous and hyperviscous interpretations, identifying the specific truncation-error terms responsible for the dissipation would require a modified-equation analysis of each numerical method.

A possible explanation for these differences lies in the distinct formulations of finite-volume and finite-difference methods. Finite-volume methods evolve cell-averaged conserved quantities through fluxes across cell interfaces, whereas finite-difference methods approximate spatial derivatives using discrete stencils. Although both approaches approximate the same governing equations, they represent spatial variations and numerical errors in fundamentally different ways. Consequently, their effective resolution and numerical dissipation need not be equivalent at the same nominal grid spacing. Beyond these differences in dissipation, the shell-to-shell transfer functions suggest that the numerical formulation may also influence how energy is redistributed throughout the turbulent cascade. Notably, the benefits of higher-order spatial reconstruction are evident even though all simulations employ the same temporal integration method, demonstrating that these improvements do not require a corresponding increase in the order of temporal integration.


\begin{figure}
    \centering
\includegraphics[width=\textwidth]{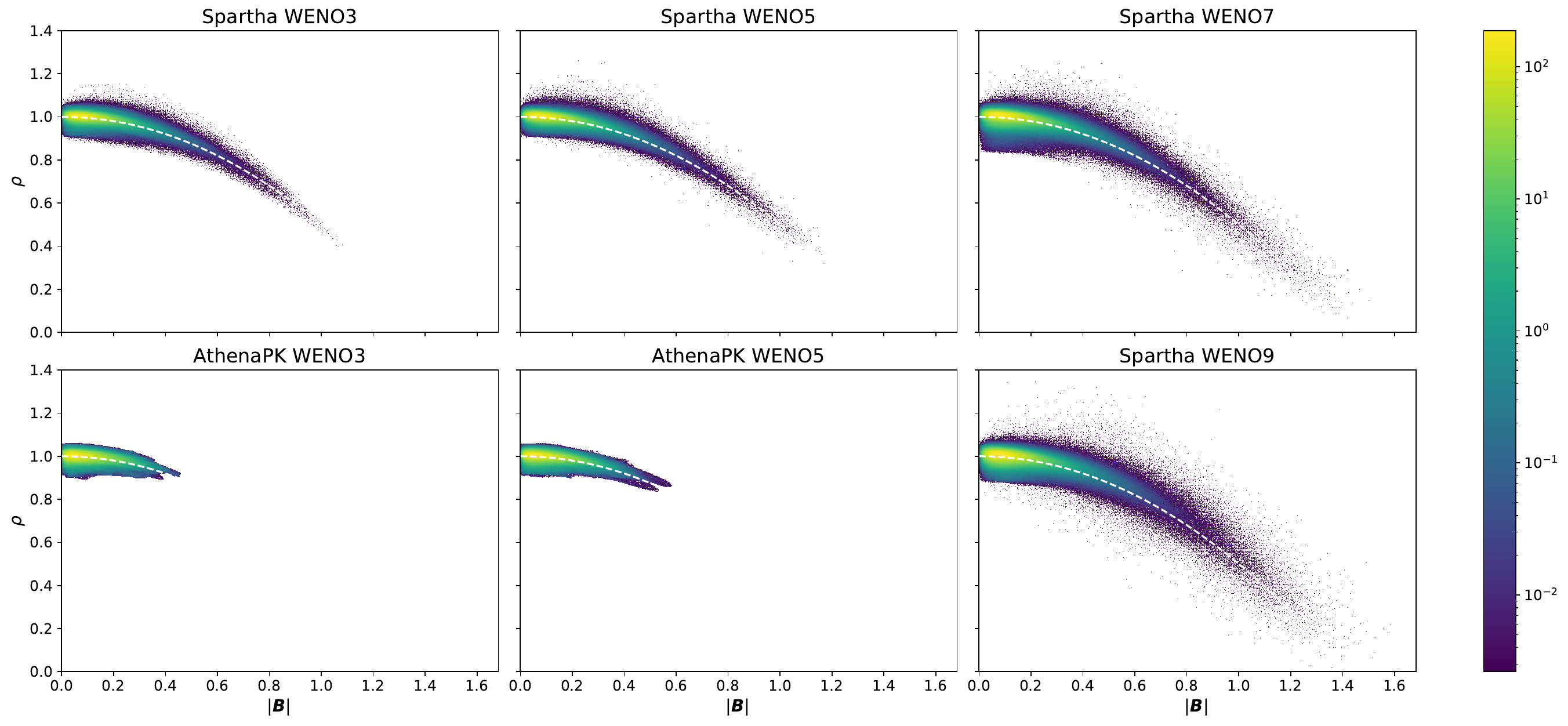}
    \caption{Joint probability density function (PDF) of mass density, $\rho$, and magnetic-field magnitude, $|\mathbf{B}|$, illustrating their statistical correlation in turbulent flow.The white dashed line indicates the total-pressure balance relation, $P_{\mathrm{tot}} = P_{\mathrm{th}} + P_{\mathrm{mag}}$.}
    \label{fig:Turb-Ms-0.2-PDFs}
\end{figure}

These observations are particularly relevant to MHD turbulence, in which the velocity and magnetic fields are coupled through nonlinear interactions and magnetic forces. Unlike hydrodynamic turbulence, where energy transfer occurs within the velocity field, MHD turbulence includes additional pathways for exchanging energy between kinetic and magnetic reservoirs. The joint probability distribution of density and magnetic-field strength provides a complementary view of these dynamics by showing how the two quantities are correlated in instantaneous snapshots of the six subsonic simulations, taken during the linear-growth phase of the magnetic field (Figure \ref{fig:Turb-Ms-0.2-PDFs}). The \textsc{AthenaPK} distributions remain more concentrated near the mean density, $\rho \approx 1$, and at relatively low magnetic field strengths, whereas the \textsc{Spartha} distributions exhibit broader tails extending toward lower densities and stronger magnetic fields. This difference indicates that the two families of numerical algorithms produce distinct joint statistical distributions of density and magnetic-field strength, complementing the differences observed in their energy spectra and transfer functions. Despite these differences, all six distributions exhibit a trend consistent with approximate total-pressure balance, $P_{\mathrm{tot}} = P_{\mathrm{th}} + P_{\mathrm{mag}} = \mathrm{constant}$, as indicated by the white dashed line. This relationship reflects the interplay between thermal and magnetic pressure, whereby regions of stronger magnetic fields are associated with lower thermal pressure and, consequently, lower density, highlighting the role of magnetic pressure in shaping the density structure of the turbulent flow.

These results also motivate further investigation into the relationship between numerical discretization, effective dissipation, and turbulent energy transfer. Although the present comparisons identify systematic differences between the \textsc{Spartha} and \textsc{AthenaPK} configurations, the codes differ in more than their finite volume and finite difference formulations. Isolating the contributions of these individual components will require controlled comparisons in which the numerical formulation, reconstruction order, and other algorithmic choices are varied independently where possible. A more detailed analysis of the effective truncation errors and their relationship to the measured energy-transfer functions would help determine whether the observed differences arise primarily from the scale dependence of numerical dissipation or from broader changes in the dynamics of the discrete system.

Overall, this work demonstrates that evaluating numerical methods for MHD turbulence requires more than comparing their formal order of accuracy or the range of wavenumbers visible in their energy spectra. The energy-transfer functions, scale-wise budgets, and effective dissipation fits reveal complementary aspects of numerical behavior, showing that different configurations can represent the turbulent cascade and dissipate energy in distinct ways. These distinctions are particularly important for LES, where SGS models must account for the effects of unresolved turbulent motions while operating alongside the inherent dissipation of the numerical method. Understanding the spectral properties of numerical dissipation and energy transfer is therefore essential for developing and calibrating effective subgrid models that complement, rather than duplicate or interfere with, the behavior of the underlying numerical scheme. By combining these diagnostics with a high-order implementation of the UCT framework, this study provides a basis for more detailed investigations of the ways that numerical methods influence the representation of turbulent MHD dynamics.

\Needspace{5\baselineskip}

\section{Summary and Conclusions} \label{section:Conclusions}

In this work, we presented and evaluated \textsc{Spartha} \cite{spartha}, an arbitrarily high-order finite-difference \textsc{WENO} extension of the UCT framework for ideal MHD \cite{rossmanith_unstaggered_2006, helzel_unstaggered_2011, helzel_high-order_2013,christlieb_finite_2014}. We validated the method across a wide range of standard numerical tests, demonstrating the high-order algorithm's ability to capture fine-scale structures, achieve the expected order of accuracy, and preserve the magnetic divergence-free constraint to machine precision. We then analyzed forced, nearly isothermal MHD turbulence in subsonic and nearly incompressible regimes using three complementary diagnostics: energy spectra, shell-to-shell energy transfer functions, and scale-wise energy budgets. By comparing the high-order finite-difference method with a reference second-order finite-volume method, \textsc{AthenaPK} \cite{parthenon-hpc-labathenapk}, we further investigated how the numerical formulation influences the representation of the turbulent cascade and the associated spectral distribution of energy transfer and dissipation. The main findings from these turbulence comparisons are summarized as follows:

\begin{enumerate}
\item The kinetic and magnetic energy spectra revealed differences in the range of active wavenumbers captured by each configuration. Higher-order reconstruction in \textsc{Spartha} extended the spectra to smaller spatial scales, with the spectral turnover shifting toward higher wavenumbers, indicating that the turbulent cascade is captured over a broader range of wavenumbers.

\item The shell-to-shell energy transfer functions showed that kinetic-to-kinetic and magnetic-to-magnetic energy cascades are predominantly local in wavenumber space. The scale-wise energy budgets further demonstrated that magnetic tension mediates a substantial net transfer of energy from magnetic to kinetic energy, while the contribution from magnetic pressure is considerably smaller.

\item The scale-wise rates of energy change provided further insight into how numerical configurations distribute energy transfer across spatial scales. In particular, the peak-defined dissipation wavenumber shifted toward higher wavenumbers with increasing reconstruction order in \textsc{Spartha}, indicating that higher-order configurations sustain energy transfer to smaller scales. Compared with \textsc{Spartha}, \textsc{AthenaPK} exhibited broader energy-transfer profiles, consistent with their larger measured FWHM values, with appreciable activity extending beyond the peak-defined dissipation wavenumber.

\item The effective numerical dissipation fits revealed fundamental differences in the scale dependence of numerical dissipation between the two formulations. The \textsc{AthenaPK} results were better described by functional forms that closely approximate terms corresponding to a standard physical viscosity and resistivity, whereas the \textsc{Spartha} results were better captured by higher-order dissipation terms, suggesting fundamental differences in how the two formulations dissipate energy across different ranges of scales. These differences are also reflected in the joint probability distributions of density and magnetic field strength, with \textsc{Spartha} exhibiting broader distributions extending toward lower densities and stronger magnetic fields. Together, these findings demonstrate that the choice of numerical formulation influences not only the scale dependence of effective numerical dissipation but also the resulting statistical structure of the turbulent flow.

\end{enumerate}

Taken together, these results demonstrate the value of combining spectral, scale-wise energy transfer, and statistical diagnostics to assess numerical methods for MHD turbulence. While higher-order reconstruction can extend the range of dynamically active scales, differences in the energy spectra, scale-wise energy transfer, and resulting density and magnetic-field distributions reflect variations in the effective numerical dissipation. These variations influence the dissipative turnover and, consequently, the range of scales over which turbulent dynamics are represented. As a result, numerical configurations exhibit their most pronounced differences near the dissipative range, while the larger-scale dynamics remain comparatively less affected. This work establishes a framework for investigating how numerical discretizations influence the effective dynamic range of MHD simulations and provides a basis for further studies of high-order numerical methods.


\printcredits

\section*{Declaration of competing interest}

The authors declare that they have no known competing financial interests or personal relationships that could have appeared to
influence the work reported in this paper.

\section*{Acknowledgements}

The authors would like to thank Dr. Sigal Gottlieb for her insightful discussions on WENO methods and Dr. Omkar B. Shende for his helpful discussions on the method of modified equation analysis. This work was supported by the U.S. Department of Energy (DOE), Office of Science, Advanced Scientific Computing Research (ASCR), under Award No. DE-SC0023164, and by the DOE National Nuclear Security Administration (NNSA) through the Predictive Science Academic Alliance Program (PSAAP-IV), under Award No. DE-NA0004265.
P.G.~acknowledges funding by the Deutsche Forschungsgemeinschaft (DFG, German Research Foundation) - 555983577. This work also utilized computational resources and services provided by the Institute for Cyber-Enabled Research at Michigan State University. Additional computing support was provided by the Lawrence Livermore National Laboratory Advanced Simulation and Computing (ASC) Program on the Tuolumne supercomputer, managed by Livermore Computing.

\section*{Data availability}

The data that support the findings of this study are available from the corresponding author upon reasonable request.

\bibliographystyle{abbrv}
\bibliography{references}

\end{document}